\documentclass{article}

\PassOptionsToPackage{dvipsnames,table}{xcolor}
\usepackage{styles/diffo-preprint}
\usepackage[datamodel=acmdatamodel,style=acmnumeric,natbib=true]{biblatex}
\usepackage{siunitx}
\newcommand{\diffo}{\textsc{Diffo}}

\newcommand{\orig}{f}
\newcommand{\copytested}{m}
\newcommand{\copyproved}{m'}
\newcommand{\pre}{P}
\newcommand{\post}{Q}
\newcommand{\same}{\approx}
\newcommand{\thms}{T}

\usepackage{aliascnt}
\theoremstyle{plain}

\newcommand{\aliastheorem}[2]{%
  \newaliascnt{#1}{theorem}%
  \newtheorem{#1}[#1]{#2}%
  \aliascntresetthe{#1}%
  \expandafter\providecommand\csname #1autorefname\endcsname{#2}%
}
\aliastheorem{proposition}{Proposition}
\aliastheorem{lemma}{Lemma}
\aliastheorem{corollary}{Corollary}
\theoremstyle{definition}
\aliastheorem{definition}{Definition}

\usepackage{array}
\usepackage{needspace}
\usepackage{placeins}
\usepackage{wrapfig}
\usepackage{fontawesome5}
\usepackage{xurl}
\newcommand{\authAgent}{\textcolor{origblue}{\faRobot}}
\newcommand{\authNone}{\textcolor{black!45}{--}}

\AtBeginDocument{%
  \Urlmuskip=0mu\relax
  \renewcommand{\sectionautorefname}{Section}%
  \renewcommand{\subsectionautorefname}{Section}%
  \renewcommand{\subsubsectionautorefname}{Section}%
  \hypersetup{linkcolor=origblue,citecolor=origblue,urlcolor=origblue}%
}
\DeclareRobustCommand{\appautoref}[1]{%
  \begingroup
  \renewcommand{\sectionautorefname}{Appendix}%
  \renewcommand{\subsectionautorefname}{Appendix}%
  \renewcommand{\subsubsectionautorefname}{Appendix}%
  \autoref{#1}%
  \endgroup
}

\appto{\bibsetup}{\raggedright}
\appto{\biburlsetup}{\Urlmuskip=0mu\relax}

\renewbibmacro*{swurl+urldate}{%
  \iffieldundef{urlyear}%
    {}%
    {\usebibmacro{urldate}\addspace}%
  \ifhyperref%
    {\href{\strfield{url}}{\nolinkurl{\strfield{url}}}}%
    {\edef\temp{\noexpand\nolinkurl{\strfield{url}}}\temp}}

\usepackage{tikz}
\usetikzlibrary{arrows.meta,positioning,calc,fit}
\definecolor{origblue}{HTML}{4B6E8C}
\definecolor{leanochre}{HTML}{B59862}
\definecolor{diffred}{HTML}{A3525B}
\tikzset{
  fig/.style={
    execute at begin picture={%
      \def\footnotesize{\fontsize{8}{9.5}\selectfont}%
      \def\scriptsize{\fontsize{7}{8.4}\selectfont}%
    },
    font=\sffamily\fontsize{8}{9.5}\selectfont,
    >={Stealth[length=4.5pt,width=3.5pt]},
    line width=0.6pt
  },
  box/.style={draw=black!60, fill=white, rounded corners=2pt, align=left, inner sep=4pt,
    execute at begin node={\hyphenpenalty 10000\relax\exhyphenpenalty 10000\relax}},
  orig/.style={box, draw=origblue!70, fill=origblue!9},
  lean/.style={box, draw=leanochre!80, fill=leanochre!12},
  diff/.style={box, draw=diffred!70, fill=diffred!9},
  note/.style={box, draw=black!28, fill=black!3.5, text=black!85},
  quiet/.style={box, draw=black!40, dashed, fill=white, text=black!70},
  ask/.style={box, rounded corners=9pt, align=center},
  head/.style={font=\sffamily\fontsize{8}{9.5}\selectfont\bfseries},
  tiny/.style={font=\sffamily\fontsize{7}{8.4}\selectfont},
  lab/.style={font=\sffamily\fontsize{7}{8.4}\selectfont, text=black!70, inner sep=1.5pt,
    execute at begin node={\hyphenpenalty 10000\relax\exhyphenpenalty 10000\relax}},
  flow/.style={->, draw=black!65},
}
\usepackage{colortbl}
\newcommand{\figorig}[1]{\textcolor{origblue}{#1}}
\newcommand{\figlean}[1]{\textcolor{leanochre!78!black}{#1}}
\newcommand{\figdiff}[1]{\textcolor{diffred}{#1}}

\usepackage{tcolorbox}
\tcbuselibrary{skins}
\newcommand{\rqtakeaway}[2]{%
  \begin{tcolorbox}[
    enhanced,
    colback=origblue!8,
    colframe=origblue!25,
    boxrule=0.4pt,
    borderline west={2pt}{0pt}{origblue!80},
    arc=1.5pt,
    left=6pt, right=5pt, top=2pt, bottom=2pt,
    before skip=3pt, after skip=2pt,
  ]%
    \small\textbf{\textcolor{origblue}{#1 takeaway.}} #2%
  \end{tcolorbox}%
}

\usepackage{listings}
\lstdefinelanguage{lean4}{
  morekeywords=[1]{def,theorem,lemma,example,fun,if,then,else,let,in,match,with,by,where,structure,inductive,class,instance,import,open,namespace,end,sorry,have,show,from,do,return},
  morekeywords=[2]{Prop,Type,Sort,Nat,Int,Fin,Bool,Float,String,UInt64,Option,Except,F64},
  morekeywords=[3]{decide,simp,rw,exact,apply,intro,cases,induction,absurd,omega,rfl},
  sensitive=true,
  morecomment=[l]{--},
  morecomment=[s]{/-}{-/},
  morestring=[b]",
}
\papertitle[Diffo: Differential Auditing of Formalizations of Code]{%
  \diffo: Differential Auditing of Formalizations of Code%
}
\paperrunningtitle{\diffo: Differential Auditing of Formalizations of Code}
\paperauthors{Yifeng He\textsuperscript{1}\quad Yinzhe Zhao\textsuperscript{2,*}\quad Hao Chen\textsuperscript{3}}
\papershortauthors{Yifeng He, Yinzhe Zhao, and Hao Chen}
\paperaffiliations{%
  \textsuperscript{1}University of California, Davis\enspace\textperiodcentered\enspace
  \textsuperscript{2}Zhejiang University\enspace\textperiodcentered\enspace
  \textsuperscript{3}The University of Hong Kong%
}
\papernote{\textsuperscript{*}Work done during internship at UC Davis.}
\paperabstract{Developers and coding agents increasingly label existing software ``verified in Lean'' after writing a formal verification model in a proof assistant and proving theorems about the model.
Yet ``verified in Lean'' does not mean the program is correct: Lean checks only the model, and without evidence that theorems transfer, valid proofs routinely coexist with bugs in both the model and the original program.
We formulate this \emph{transfer problem}: a theorem about a model transfers to the original at an input if its statement holds of the original's outcome there.
We give three conditions under which proved theorems rule out a discrepancy between the model and the original, derive five exhaustive, minimal reasons why proved theorems and a discrepancy can coexist (mechanized in Lean), and characterize what proofs, translators, and tests establish.
We survey 279 public Lean repositories that formalize software and find that only 20 (7.2\%) run the original and an executable model on shared inputs. Existing checks fail outside the inputs or definitions their authors chose.
We present \diffo{}, which audits a finished formalization of an original in any language by pairing every executable Lean definition (including every copy) with its counterpart, validating test harnesses against silent agreement, running property-based differential testing, and classifying discrepancies against proved theorems.
Across 34 public Lean models, \diffo{} finds 148 distinct errors in 19 repositories (138 in models and 10 across six originals, spanning all five reasons). We reported 144 of them, and maintainers have fixed 37 and confirmed six more so far.
}
\papercode{\href{https://github.com/pae-labs/Diffo}{github.com/pae-labs/Diffo}}
\papercorrespondence{%
  Yifeng He (\href{mailto:yfhe.cs@gmail.com}{yfhe.cs@gmail.com}),
  Hao Chen (\href{mailto:chenho@hku.hk}{chenho@hku.hk})%
}

\begin{document}

\makepaperheader

\section{Introduction}\label{sec:intro}

Software verification teams and researchers have long used proof assistants to verify existing programs by writing a \emph{model} in the proof assistant's language and proving theorems about it. For example, seL4 connected an operating-system kernel's C code to Isabelle/HOL~\citep{klein2009sel4}, \citet{breitner2018hstocoq} converted Haskell's \texttt{containers} library to Coq, \citet{ho2022aeneas} translated Rust into functional models with Aeneas, and the Cedar team built a Lean model beside its Rust implementation~\citep{disselkoen2024cedar}.
Coding agents now bring this workflow to general developers, writing Lean models~\citep{moura2021lean4}, proving theorems, and reporting programs as verified. Recent systems migrate whole applications~\citep{ye2026aqueduct}, benchmarks evaluate agent-built repositories~\citep{ye2026vero}, and public repositories model large parts of CPython~\citep{pythonformalization} and Julia's standard library~\citep{juliainlean} (\num{12396} definitions).
We call the model and its theorems a \emph{formalization}, and the program it describes the \emph{original}.

A program labeled ``verified in Lean'' through a model carries no guarantee that the program itself is correct: the proof assistant checks only that the theorems hold of one model definition, not that they hold of the original.
Projects rarely prove that the model agrees with the original. Instead, they rely on prose claims or four operational checks:
\begin{enumerate*}[label=(\roman*)]
  \item a translator deriving the model from source,
  \item source-line citations,
  \item test vectors copied from the original, or
  \item differential tests running both sides on shared inputs.
\end{enumerate*}
Across 279 public Lean software formalizations, only 20 (7.2\%) run the original and an executable model on shared inputs.
Even agentic migrations leave gaps. For instance, \citet{ye2026aqueduct} report that their Lean ports pass 87.68\% of hidden original tests.

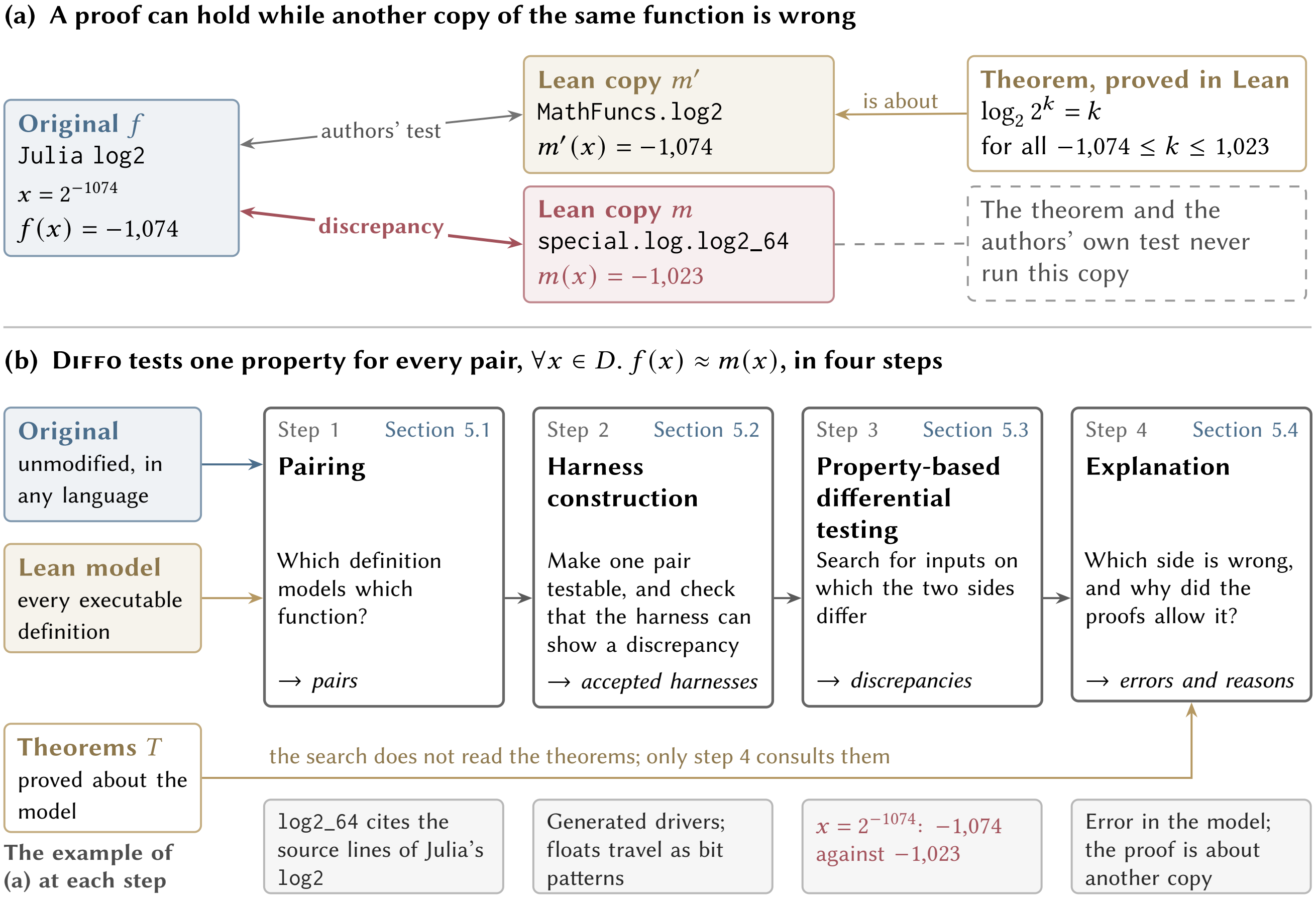
\begin{figure}[tb]
  \centering
  \resizebox{\linewidth}{!}{\begin{tikzpicture}[fig]
  \node[head, anchor=west, inner sep=0pt] at (0,0) {(a)\enspace A proof can hold while another copy of the same function is wrong};

  \node[lean, text width=3.0cm, anchor=north west] (mp) at (5.5,-0.40)
    {\textbf{\figlean{Lean copy $\copyproved$}}\\ \texttt{MathFuncs.log2}\\[1pt] $\copyproved(x) = \num{-1074}$};
  \node[diff, text width=3.0cm, anchor=north west] (m) at (5.5,-1.78)
    {\textbf{\figdiff{Lean copy $\copytested$}}\\ \texttt{special.log.log2\_64}\\[1pt] \figdiff{$\copytested(x) = \num{-1023}$}};
  \node[orig, text width=2.2cm, anchor=west] (f) at (0,-1.70)
    {\textbf{\figorig{Original $\orig$}}\\ \texttt{Julia log2}\\[2pt] {\scriptsize $x = 2^{-1074}$}\\[1pt] $\orig(x) = \num{-1074}$};
  \node[lean, fill=white, text width=3.3cm, anchor=north west] (thm) at (10.2,-0.40)
    {\textbf{\figlean{Theorem, proved in Lean}}\\ $\log_2 2^k = k$\\[1pt] for all $\num{-1074} \le k \le \num{1023}$};
  \node[quiet, text width=3.3cm, anchor=north west] (never) at (10.2,-1.78)
    {The theorem and the authors' own test never run this copy};

  \draw[flow, draw=leanochre] (thm.west) -- node[lab, above, text=leanochre!78!black] {is about} (mp.east);
  \draw[flow, <->, draw=black!55] ($(f.east)+(0,0.35)$) -- node[lab, fill=white, inner sep=1pt] {authors' test} (mp.west);
  \draw[flow, <->, draw=diffred, line width=0.9pt] ($(f.east)+(0,-0.35)$) -- node[lab, fill=white, inner sep=1pt, text=diffred] {\textbf{discrepancy}} (m.west);
  \draw[draw=black!45, dashed] (m.east) -- (never.west);

  \draw[black!25] (0,-3.28) -- (13.85,-3.28);
  \node[head, anchor=west, inner sep=0pt] at (0,-3.65) {(b)\enspace \diffo{} tests one property for every pair, $\forall x \in D.\ \orig(x) \same \copytested(x)$, in four steps};

  \node[orig, text width=1.8cm, anchor=north west] (orig) at (0,-4.12) {\textbf{\figorig{Original}}\\ {\scriptsize unmodified, in any language}};
  \node[lean, text width=1.8cm, anchor=north west] (model) at ($(orig.south west)+(0,-0.22)$) {\textbf{\figlean{Lean model}}\\ {\scriptsize every executable definition}};

  \foreach \i/\x/\title/\body/\out/\secref in {
      1/2.75/Pairing/{Which definition models which function?}/{pairs}/sec:pairing,
      2/5.60/{Harness construction}/{Make one pair testable, and check that the harness can show a discrepancy}/{accepted harnesses}/sec:harness,
      3/8.45/{Property-based differential testing}/{Search for inputs on which the two sides differ}/{discrepancies}/sec:testing,
      4/11.30/Explanation/{Which side is wrong, and why did the proofs allow it?}/{errors and reasons}/sec:explanation} {
    \node[box, text width=2.25cm, anchor=north west, line width=0.8pt] (s\i) at (\x,-4.12)
      {{\scriptsize\color{black!60} Step \i\hfill \autoref{\secref}}\\[2pt]
       \parbox[t][2.8\baselineskip][t]{2.25cm}{\raggedright\bfseries\title}\\[1pt]
       \parbox[t][3.6\baselineskip][t]{2.25cm}{\raggedright\scriptsize \body}\\[1pt]
       {\scriptsize $\rightarrow$ \emph{\out}}};
  }

  \draw[flow, draw=origblue] (orig.east) -- (orig.east -| s1.west);
  \draw[flow, draw=leanochre] (model.east) -- (model.east -| s1.west);
  \foreach \a/\b in {1/2, 2/3, 3/4} {
    \draw[flow] (model.east -| s\a.east) -- (model.east -| s\b.west);
  }
  \node[lean, fill=white, text width=1.8cm, anchor=north west] (T) at ($(0,0 |- s1.south)+(0,-0.16)$) {\textbf{\figlean{Theorems $\thms$}}\\ {\scriptsize proved about the model}};
  \draw[flow, draw=leanochre] (T.east) -- (T.east -| s4.south) -- (s4.south);
  \node[lab, text=leanochre!78!black, anchor=south west] at ($(T.east -| s1.west)+(0,0.03)$) {the search does not read the theorems; only step~4 consults them};

  \coordinate (rowB) at ($(T.east)+(0,-0.22)$);
  \node[lab, anchor=north west, text width=2.1cm, align=left, inner sep=0pt] at ($(T.south west)+(0,-0.10)$) {\textbf{The example of (a) at each step}};
  \foreach \i/\ex in {
      1/{\texttt{log2\_64} cites the source lines of Julia's \texttt{log2}},
      2/{Generated drivers; floats travel as bit patterns},
      3/{\figdiff{$x = 2^{-1074}$: \num{-1074} against \num{-1023}}},
      4/{Error in the model; the proof is about another copy}} {
    \node[note, tiny, text width=2.25cm, anchor=north west] (e\i) at (s\i.west |- rowB) {\parbox[t][2.4\baselineskip][t]{2.25cm}{\raggedright\ex}};
  }
\end{tikzpicture}}
  \caption{Overview of \diffo{}. (a)~Two copies of \texttt{log2} in julia-in-lean at $x = 2^{-1074}$. (b)~The four auditing steps. Arrows at the bottom of each box name outputs handed forward, and the bottom row traces (a). Blue marks the original, ochre the Lean side, and crimson a discrepancy.}
  \label{fig:overview}
  \Description{Two panels. The first shows a theorem about one Lean copy of log2 while another copy differs from Julia. The second shows the original and the Lean model entering four steps in a row, pairing, harness construction, property-based differential testing, and explanation, while the theorems enter only the last step.}
\end{figure}

A public formalization of Julia's standard library~\citep{juliainlean} illustrates how this gap survives even when both proofs and differential tests exist (\autoref{fig:overview}a).
The repository proves that $\log_2 2^k = k$ for every integer $k$ from \num{-1074} to \num{1023}, covering every 64-bit float power of two.
The proof is valid, yet the repository contains two copies of the function. The theorem governs one copy, while the second returns \num{-1023} instead of \num{-1074} for the smallest positive float.
The authors' differential test includes $2^{-1074}$, but it invokes the proved copy.
Both the proof and the test are sound, yet both miss the other copy.

Yet we lack a precise account of what a proof about a model guarantees about the original, what auxiliary evidence establishes, and what a \emph{discrepancy} (an input where the two sides disagree) implies for proved theorems.
Without this account, developers and reviewers cannot weigh verification claims, and formalization authors cannot tell which checks to add.
Prior work tests models internally during development~\citep{disselkoen2024cedar,ye2026aqueduct} or audits specifications against human intent~\citep{sosso2026clever}. Neither audits finished external formalizations nor traces discrepancies back to proved theorems.

We formulate this \emph{transfer problem} in \autoref{sec:problem}. A theorem \emph{transfers} to the original at an input if its statement holds of the original's outcome there.
Three conditions on a list of proved theorems rule out a discrepancy: every theorem transfers, no theorem breaks on the tested definition, and the theorems determine the outcome uniquely.
At any discrepancy, at least one condition fails, yielding five exhaustive, minimal reasons why proved theorems and a discrepancy can coexist (mechanized in Lean) and characterizing what proofs, translators, and tests establish.

We apply this framework to analyze 279 public Lean repositories (\autoref{sec:practice}), mapping their five kinds of auxiliary evidence to our transfer conditions and showing how each operational check fails outside the inputs and definitions authors chose.

To audit formalizations systematically from outside, we present \diffo{} (\autoref{sec:method}).
Given an unmodified original in any language and its Lean formalization, \diffo{} executes four steps (\autoref{fig:overview}b): pairing every executable Lean definition (including every copy) with its counterpart, validating each test harness through seven checks against silent agreement, running property-based differential testing, and classifying discrepancies against proved theorems.
Because missing pairs and agreement-masking harnesses fail silently whereas replay exposes mismatched pairs and false discrepancies, \diffo{} pairs every compiled candidate and checks harnesses with planted mutations.

We evaluate \diffo{} on 34 public Lean models, comprising 14 hand-picked models across eight languages and a 20-repository sample drawn under a fixed rule (\autoref{sec:evaluation}).
\diffo{} uncovers 148 distinct errors across 19 repositories (138 in models across 11/14 hand-picked and 7/16 sample models \emph{connected} with at least one paired, validated harness, and 10 across six originals: FalkorDB, Haskell's \texttt{cborg}, Jinja2, Eclipse ELK, Rust SHA-1 in \texttt{verified-fips-in-rust}, and \texttt{getAccountId} in Pi~1.5.2). We reported 144 of them, and maintainers have fixed 37 and confirmed six more.
All five reasons occur across public repositories. Even proved, tested functions fail through duplicate copies or omitted preconditions, while in our fixed-rule sample 55 of 66 faulty model units lack any author-written theorem naming the tested definition.
With \diffo{}'s pairs and validated harnesses, plain random inputs expose errors in 58 of those 66 units (original-only generators in 62/66), whereas a bare coding agent given the same four-hour budget reproduces errors in only 5/66 (3/7 faulty models).

\needspace{4\baselineskip}
We make four contributions:
\begin{itemize}
  \item \textbf{Transfer-problem formulation.} We formalize theorem transfer across multiple copies, multi-call properties, and outcome-dependent preconditions, prove our five-reason taxonomy exhaustive and minimal in Lean, and prove search completeness (\autoref{sec:problem}).
  \item \textbf{Analysis of current practice.} We survey 279 public Lean repositories, classify five kinds of transfer evidence, and show how each operational check fails in practice (\autoref{sec:practice}).
  \item \textbf{External auditing method and tool.} We present \diffo{}, auditing unmodified originals and Lean models via copy-aware pairing, seven harness checks against silent agreement, property-based differential testing, and theorem classification (\autoref{sec:method}).
  \item \textbf{Empirical study of 34 public Lean models.} We audit 14 hand-picked and 20 sampled models, uncovering 148 errors across 19 repositories and showing that pairing and harness validation outweigh input sophistication or testing time (\autoref{sec:evaluation}).
\end{itemize}

\section{Background}\label{sec:background}

We review three concepts used throughout the paper: Lean models of existing software, multiple copies of one function, and property-based differential testing.

\subsection{Lean models and multiple copies}

Lean is both an executable functional programming language and a proof assistant whose kernel accepts a theorem only after checking its proof~\citep{moura2021lean4}.
To verify an existing program in another language, an author models its functions in Lean, either through a translator~\citep{breitner2018hstocoq,ho2022aeneas,gupta2026pastalean,singavarapu2026ledger} or directly by hand or with coding agents.
Even with a translator, projects often write a high-level specification whose equivalence to the generated code still needs proof (\autoref{sec:practice}).

\begin{figure}[t]
  \centering
  \input{listings/copies}
  \caption{Example from julia-in-lean. In the theorem, \texttt{k} ranges over $0, \dots, \num{2097}$, so $\texttt{k} - \num{1074}$ covers every 64-bit power of two from \num{-1074} to \num{1023}.}
  \label{fig:copies}
  \Description{Lean code of two expressions that differ only in whether a natural number is converted to an integer before 54 is subtracted, and the statement of the theorem about log2.}
\end{figure}

Models depart from their originals both deliberately (e.g., modeling 64-bit counters as unbounded integers to simplify proofs) and accidentally, because Lean assigns different semantics to familiar operators: natural-number subtraction saturates at zero ($5 - 7 = 0$), division by zero yields $0$, and out-of-range array accesses can return defaults.
Large formalizations also frequently contain multiple \emph{copies} of one function: a concise definition for proofs, a line-by-line transcription, or separate definitions written by parallel agents.
A theorem governs only the copy named in its statement unless the copies are proved equal.
We show both \texttt{log2} copies in \autoref{fig:copies}. Julia scales subnormal inputs by $2^{54}$ and subtracts $54$ from the exponent. The proved copy subtracts in \texttt{Int}, whereas the second copy (and public \texttt{log}) uses \texttt{Nat}, clamping negative exponents to zero.

\subsection{Property-based differential testing}

Differential testing executes two implementations on shared inputs and reports disagreements~\citep{mckeeman1998differential}, avoiding a separate test oracle~\citep{barr2015oracle}.
Property-based testing checks an executable property over generated inputs and reduces counterexamples~\citep{claessen2000quickcheck}.
Checking agreement between two implementations is a \emph{differential property}~\citep{goldstein2024pbt} that exposes concrete inputs where the two sides diverge without requiring an independent specification.

\section{The transfer problem of formalization}\label{sec:problem}

A proof about a model is evidence about a program only if the proved statement also holds of the program.
We call this step \emph{transfer}.
We define when a theorem transfers, give three conditions under which proved theorems rule out a discrepancy between an original and a model definition, derive five exhaustive and minimal reasons why proved theorems and a discrepancy can coexist, characterize what proofs, translators, and tests establish about transfer, and formulate the auditing problem.
We mechanized every definition and proposition of this section in Lean.

\subsection{Originals, definitions, and discrepancies}

Let $\orig$ be a function of the original and $\copytested$ the Lean definition under test.
Both map an input in $X$ to an \emph{outcome} in $Y$: a value, an error, or a refusal of the input.
We assume inputs and outcomes of both sides have been converted into $X$ and $Y$. The harness in \autoref{sec:method} performs these conversions.
A reflexive relation $\same$ on $Y$, the \emph{comparison policy}, specifies when two outcomes count as equal.
The pair has an \emph{input domain} $D \subseteq X$ of compared inputs.

\begin{definition}[Discrepancy]
  An input $x \in D$ is a \emph{discrepancy} between $\orig$ and $\copytested$ if $\orig(x) \not\same \copytested(x)$.
  Otherwise $\orig$ and $\copytested$ \emph{agree} at $x$. They agree on $D' \subseteq D$ if they agree at every $x \in D'$.
\end{definition}

A discrepancy requires no theorem.
Because refusals are outcomes, a model that refuses an input the original accepts disagrees with the original there.

\subsection{Theorems, transfer, and conditions ruling out discrepancies}

For a paired original function $\orig$ and tested definition $\copytested$, let $\thms$ be a finite list of proved theorems intended for that operation (in our audits, every author-written theorem governing $\copytested$ or another copy paired with $\orig$).
We take Lean proofs as valid (no admitted \texttt{sorry} or unsound axiom).
A common shape for a theorem $t \in \thms$ pairs a precondition $\pre_t$ and a conclusion $\post_t$ relating an input to the outcome of some Lean definition $\copyproved_t$:
\begin{equation}\label{eq:theorem}
  \forall x.\ \pre_t(x, \copyproved_t(x)) \to \post_t(x, \copyproved_t(x)).
\end{equation}
The definition $\copyproved_t$ need not be the tested definition $\copytested$ because a model can hold multiple copies.
Because some preconditions inspect the return value, $\pre_t$ takes both input and outcome, allowing us to evaluate $\pre_t$ and $\post_t$ on $\copyproved_t(x)$, $\copytested(x)$, or $\orig(x)$.

\begin{definition}[Breaking a theorem and transfer]
  An outcome $y$ \emph{breaks} theorem~$t$ of form~\eqref{eq:theorem} at $x$ if $\pre_t(x, y)$ holds and $\post_t(x, y)$ does not.
  Theorem~$t$ \emph{transfers to the original at} $x$ if $\orig(x)$ does not break it, and is \emph{false of the original at} $x$ otherwise. It transfers on $D' \subseteq D$ if it transfers at every $x \in D'$.
\end{definition}

Claiming that a proved theorem describes the program asserts transfer at every input.
Lean checks that $\copyproved_t(x)$ never breaks~$t$, not $\orig(x)$. A single input where $\orig(x)$ breaks~$t$ refutes transfer.

A list $\thms$ \emph{determines the outcome at} $x$ if any two outcomes $y, y' \in Y$ that break no theorem of $\thms$ at $x$ satisfy $y \same y'$.
The \texttt{log2} theorem (\autoref{fig:copies}) determines the outcome at all \num{2098} powers of two by fixing the value uniquely, whereas a compression round-trip law does not fix the compressed bytes.

\begin{proposition}\label{prop:conditions}
  Suppose that, at an input $x$,
  \begin{enumerate*}[label=(\arabic*)]
    \item $\orig(x)$ breaks no theorem of $\thms$;
    \item $\copytested(x)$ breaks no theorem of $\thms$; and
    \item $\thms$ determines the outcome at $x$.
  \end{enumerate*}
  Then $\orig(x) \same \copytested(x)$, directly from~(1)--(3).
\end{proposition}

Contrapositively, at any discrepancy $x$ ($\orig(x) \not\same \copytested(x)$), at least one condition fails. Condition~(1) states that every $t \in \thms$ transfers at $x$, and Condition~(2) holds automatically whenever every $t \in \thms$ is proved about $\copytested$, so~(2) can fail only when some theorem governs another copy $\copyproved_t$.

\subsection{Five reasons why theorems allow a discrepancy}

The ways the three conditions can fail at a discrepancy $x$ yield five \emph{reasons} why $\thms$ allowed the discrepancy (\autoref{tab:five-reasons}).
When neither $\orig(x)$ nor $\copytested(x)$ breaks a theorem, Condition~(3) fails in three distinct ways: $\thms$ is empty, no precondition holds for $\copytested(x)$ (so no theorem governs the model's outcome at $x$, which we call \emph{leaves $x$ out}), or some precondition holds for $\copytested(x)$ while $\thms$ still admits both distinct outcomes $\orig(x)$ and $\copytested(x)$.

\begin{table}[tb]
  \centering
  \small
  \caption{The five reasons at a discrepancy $x$ ($\orig(x) \not\same \copytested(x)$). An outcome $y$ breaks $t$ at $x$ if $\pre_t(x, y) \land \neg \post_t(x, y)$. Because Lean checks each $t \in \thms$ on its proved definition $\copyproved_t$, $\copytested(x)$ can break $t$ only when $\copytested \neq \copyproved_t$. \emph{Cond.} names the condition of \autoref{prop:conditions} that fails.}
  \label{tab:five-reasons}
  \setlength{\tabcolsep}{5pt}
\renewcommand{\arraystretch}{1.22}
\setlength{\aboverulesep}{0pt}
\setlength{\belowrulesep}{0pt}
\begin{tabular}{>{\raggedright\arraybackslash}p{0.185\textwidth}>{\raggedright\arraybackslash}p{0.34\textwidth}c>{\raggedright\arraybackslash}p{0.315\textwidth}}
  \toprule
  Reason & Holds at $x$ if & Cond. & Implication for verification \\
  \midrule
  \rowcolor{diffred!9}
  No theorem & $\thms$ is empty & 3 & Nothing was claimed \\
  \rowcolor{origblue!9}
  False of the original & $\orig(x)$ breaks a theorem of $\thms$ & 1 & The claim fails on the original \\
  \rowcolor{leanochre!12}
  Another copy & $\copytested(x)$ breaks a theorem of $\thms$ & 2 & The theorem is proved, but not about the tested definition \\
  Leaves $x$ out & $\thms$ is not empty, and $\pre_t(x, \copytested(x))$ fails for every $t \in \thms$ & 3 & The claims do not cover the model's outcome \\
  \rowcolor{black!4}
  Too weak & $\pre_t(x, \copytested(x))$ holds for some $t \in \thms$, and neither outcome breaks a theorem & 3 & The claims allow more than one outcome \\
  \bottomrule
\end{tabular}

\end{table}

\begin{proposition}\label{prop:reasons}
  For every pair of functions $\orig$ and $\copytested$, reflexive policy $\same$, discrepancy $x$ with $\orig(x) \not\same \copytested(x)$, and theorem list $\thms$:
  \begin{enumerate*}[label=(\roman*)]
    \item at least one of the five reasons holds;
    \item two distinct reasons hold together only if one is that a theorem is false of the original;
    \item whenever neither $\orig(x)$ nor $\copytested(x)$ breaks a theorem of $\thms$, Condition~(3) fails (covering \emph{no theorem}, \emph{leaves $x$ out}, and \emph{too weak}); and
    \item no reason is redundant, as for each reason some list $\thms'$ makes it the sole reason at $x$.
  \end{enumerate*}
\end{proposition}

We discovered these reasons empirically from real errors. In \autoref{prop:reasons}, we prove that the taxonomy is complete and minimal for form~\eqref{eq:theorem} and its extensions.
A false-of-original theorem refutes a claim about the program, whereas the other four show how little true proofs constrain $\copytested$.

\paragraph{Multi-call theorems and different representations}
Many theorems relate multiple calls (such as $y_1 = \mathit{encode}(x)$ and $y_2 = \mathit{decode}(y_1)$ in $\mathit{decode}(\mathit{encode}(x)) = x$, or monotonicity) or invariants over reachable states.
Treating the tuple of observed call outcomes $(y_1, \dots, y_k)$ as one joint outcome preserves all five definitions, and Lean checks coverage, overlap, and the embedding of single-call theorems as a special case.
When $\orig$ and $\copytested$ use different representations, a correspondence relation pairs original and model values (as in refinement), and we evaluate the five reasons over related pairs, with coverage, overlap, and agreement preservation likewise verified in Lean.

\paragraph{Decision procedure, list dependence, and semantic copy detection}
To classify a discrepancy $x$ against $\thms$, we ask four yes-or-no questions in the order of \autoref{tab:five-reasons}:
\begin{enumerate*}[label=(\arabic*)]
  \item is $\thms$ empty;
  \item does $\orig(x)$ break a theorem;
  \item does $\copytested(x)$ break a theorem; and
  \item does $\pre_t(x, \copytested(x))$ fail for every $t \in \thms$?
\end{enumerate*}
The first \emph{yes} names the reason, and four \emph{no} answers mean \emph{too weak}. Placing~(2) before~(3) and~(4) ensures that any overlap with \emph{false of the original} reports the falsified theorem first.
Each question is quantifier-free at $x$, so Lean checks the answer whenever $\pre_t$ and $\post_t$ are decidable there.
Because broken theorems stay broken as $\thms$ grows, a single theorem suffices to establish \emph{false of the original} or \emph{another copy}, whereas the other three reasons depend on the full list $\thms$.
When $t$ holds of $\copyproved_t$ and $\copytested(x)$ breaks~$t$, $\copytested(x) \neq \copyproved_t(x)$ follows immediately, detecting \emph{another copy} semantically without tracing imports or notation (as in \texttt{log2}, where \num{-1074} satisfies $t$ while \num{-1023} breaks it).

\paragraph{Outcome-dependent preconditions and specification strength}
Evaluating $\pre_t$ separately on $\orig(x)$ and $\copytested(x)$ handles preconditions that inspect outcomes. When $\orig(x)$ satisfies $\pre_t$ and violates $\post_t$ while $\copytested(x)$ does not satisfy $\pre_t$, question~(2) still catches that $t$ is \emph{false of the original}. Conversely, when $\pre_t$ holds of $\orig(x)$ only because $\orig$ repaired state that $\copytested$ failed to repair, question~(4) evaluates $\pre_t$ on $\copytested(x)$ and records that the proof \emph{leaves $x$ out} rather than calling it \emph{too weak} (we examine concrete instances in \autoref{sec:evaluation}).
Finally, \emph{too weak} reflects specification strength rather than faultiness. For example, a round-trip law intentionally admits distinct valid encodings, unlike a value-fixing specification.

\subsection{Why we search for discrepancies, and what evidence establishes transfer}

Searching for discrepancies is lightweight and complete for finding theorems on $\copytested$ that fail to transfer.
Policy $\same$ \emph{respects} $t$ if $y \same y'$ never holds when $y$ breaks $t$ at $x$ and $y'$ does not.

\begin{proposition}\label{prop:complete}
  If theorem~$t$ of form~\eqref{eq:theorem} is proved about $\copytested$, $\same$ respects $t$, and $\orig(x)$ breaks $t$ at $x$, then $x$ is a discrepancy between $\orig$ and $\copytested$ (otherwise $\copytested(x)$ would break $t$, contradicting its proof).
\end{proposition}

Four consequences govern both auditing and transfer evidence:
\begin{itemize}
  \item \textbf{Theorem-blind search.} Searching for discrepancies loses no input where a theorem proved about $\copytested$ is false of the original, so the search ignores theorems, consults them afterwards, and covers unverified functions too.
  \item \textbf{Policy soundness.} Relaxing $\same$ beyond exact equality (e.g., ignoring list order) can hide violations of theorems sensitive to that detail, so every relaxation must be stated.
  \item \textbf{Copy coverage.} This guarantee (\autoref{prop:complete}) applies only to theorems proved about $\copytested$. For another copy $\copyproved_t$, $\orig$ and $\copytested$ can agree while both break $t$, and testing only $\copyproved_t$ misses bugs in $\copytested$, so an audit must pair every copy (\autoref{sec:method}).
  \item \textbf{Extent of transfer evidence.} Contrapositively, agreement between $\orig$ and $\copytested$ on $D' \subseteq D$ implies that every theorem proved about $\copytested$ and respected by $\same$ transfers on $D'$. Transfer evidence thus has two extents: inputs $D'$ and definitions $\copytested$. An equivalence proof or trusted translator covers all inputs for translated definitions, whereas finite tests establish agreement only on executed inputs and definitions (we prove in Lean that for any finite input list and outside input, some model matches $\orig$ on the list yet differs outside).
\end{itemize}

\subsection{Errors and the auditing problem}

Not every discrepancy is a fault, because a model may intentionally abstract or an input may violate a documented contract.
We count a discrepancy as an \emph{error} if we reproduce it with both sides unmodified and without \diffo{}, trace it to a root cause in one side, and either
\begin{enumerate*}[label=(\roman*)]
  \item both sides return a value; or
  \item the model refuses the input, a proved theorem approves that refusal, and the original returns a value (falsifying the theorem).
\end{enumerate*}
We track documented departures, out-of-contract inputs, other one-sided refusals, and version mismatches separately.
An error may lie in either side. When an original bug breaks a theorem, transfer still fails, and which side to fix is an engineering choice.

We now state the \emph{auditing problem}. Given an original and its formalization at fixed commits with no author assistance, an auditor must
\begin{enumerate*}[label=(\roman*)]
  \item find discrepancies between each original function and every executable model definition, each witnessed by a third-party replayable input; and
  \item classify each discrepancy against a named theorem list $\thms$ into the five reasons, with Lean-checked proofs where decidable.
\end{enumerate*}
By \autoref{prop:complete}, task~(i) is a theorem-blind search automated by \diffo{} (\autoref{sec:method}), and task~(ii) is a concrete per-input decision.

\section{How formalizations establish transfer today}\label{sec:practice}

Public software formalizations rarely carry a proof that the model agrees with its original.
Using the transfer extents of \autoref{sec:problem}, we classify the auxiliary evidence projects offer instead into five kinds, measure how common each is in public Lean repositories, and show where each operational check fails in practice (\autoref{fig:practice}).
Across current practice, behavioral checks cover only inputs and definitions chosen by authors, and bugs sit just outside that boundary.

\begin{figure}[tb]
  \centering
  \resizebox{\linewidth}{!}{\begin{tikzpicture}[fig]
  \def\xKind{0}
  \def\xInp{3.35}
  \def\xDef{4.55}
  \def\xSpc{5.75}
  \def\xGap{6.50}
  \def\xBar{9.85}
  \def\xFail{11.55}

  \newcommand{\covFull}[2]{%
    \fill[origblue] (#1,#2) circle (0.125);
    \draw[origblue!80!black, line width=0.5pt] (#1,#2) circle (0.125);
  }
  \newcommand{\covPart}[2]{%
    \begin{scope}
      \clip (#1-0.13,#2-0.13) rectangle (#1,#2+0.13);
      \fill[leanochre] (#1,#2) circle (0.125);
    \end{scope}
    \draw[leanochre!90!black, line width=0.6pt] (#1,#2) circle (0.125);
  }
  \newcommand{\covNone}[2]{%
    \fill[diffred!8] (#1,#2) circle (0.125);
    \draw[diffred, line width=0.7pt] (#1,#2) circle (0.125);
  }
  \newcommand{\miniBar}[3]{%
    \fill[black!10, rounded corners=1pt] (\xBar, #1-0.095) rectangle (\xBar+0.98, #1+0.095);
    \fill[#3, rounded corners=1pt] (\xBar, #1-0.095) rectangle (\xBar+0.98*#2, #1+0.095);
  }

  \node[head, anchor=west, inner sep=0pt] at (\xKind, 0.35) {Evidence kind};
  \node[head, anchor=center, inner sep=0pt] at (\xDef, 0.62) {Transfer coverage};
  \node[tiny, text=black!65, anchor=center, inner sep=0pt] at (\xInp, 0.25) {Broad inputs};
  \node[tiny, text=black!65, anchor=center, inner sep=0pt] at (\xDef, 0.25) {Exec.\ defs};
  \node[tiny, text=black!65, anchor=center, inner sep=0pt] at (\xSpc, 0.25) {Spec link};
  \node[head, anchor=west, inner sep=0pt] at (\xGap, 0.35) {What remains open};
  \node[head, anchor=west, inner sep=0pt] at (\xBar, 0.35) {Sample};
  \node[head, anchor=west, inner sep=0pt] at (\xFail, 0.35) {Observed failure};
  \draw[black!45, line width=0.6pt] (0, 0.02) -- (13.8, 0.02);

  \def\y{-0.42}
  \node[note, tiny, text width=2.55cm, anchor=west, inner sep=3.5pt] at (\xKind, \y) {\textbf{Prose statement}};
  \covNone{\xInp}{\y}
  \covNone{\xDef}{\y}
  \covNone{\xSpc}{\y}
  \node[tiny, anchor=west, inner sep=0pt, text=black!85] at (\xGap, \y) {Everything (no check)};
  \miniBar{\y}{0.20}{black!50}
  \node[tiny, anchor=west, inner sep=0pt] at (\xBar+1.06, \y) {4/20};
  \node[tiny, anchor=west, inner sep=0pt, text=black!45] at (\xFail, \y) {--};

  \def\y{-1.08}
  \node[note, tiny, text width=2.55cm, anchor=west, inner sep=3.5pt] at (\xKind, \y) {\textbf{Source citations}};
  \covNone{\xInp}{\y}
  \covPart{\xDef}{\y}
  \covNone{\xSpc}{\y}
  \node[tiny, anchor=west, inner sep=0pt, text=black!85] at (\xGap, \y) {Agreement \& extra copies};
  \node[tiny, anchor=west, inner sep=0pt, text=black!45] at (\xBar+0.42, \y) {--};
  \node[tiny, anchor=west, inner sep=0pt, text=diffred] at (\xFail, \y) {julia-in-lean};

  \def\y{-1.74}
  \node[lean, tiny, text width=2.55cm, anchor=west, inner sep=3.5pt] at (\xKind, \y) {\textbf{Fixed vectors}};
  \covPart{\xInp}{\y}
  \covPart{\xDef}{\y}
  \covNone{\xSpc}{\y}
  \node[tiny, anchor=west, inner sep=0pt, text=black!85] at (\xGap, \y) {All other inputs \& defs};
  \miniBar{\y}{0.45}{leanochre!85}
  \node[tiny, anchor=west, inner sep=0pt] at (\xBar+1.06, \y) {9/20};
  \node[tiny, anchor=west, inner sep=0pt, text=diffred] at (\xFail, \y) {\texttt{tensor-sieve}};

  \def\y{-2.42}
  \node[lean, tiny, text width=2.55cm, anchor=west, inner sep=3.5pt] at (\xKind, \y) {\textbf{Project diff.\ tests}};
  \covPart{\xInp}{\y}
  \covPart{\xDef}{\y}
  \covNone{\xSpc}{\y}
  \node[tiny, anchor=west, inner sep=0pt, text=black!85] at (\xGap, \y) {Unanticipated inputs/defs};
  \miniBar{\y}{0.375}{leanochre!85}
  \node[tiny, anchor=west, inner sep=0pt] at (\xBar+1.06, \y) {6/16};
  \node[tiny, anchor=west, inner sep=0pt, text=diffred, text width=2.25cm] at (\xFail, \y) {\texttt{lean4-partax}, \texttt{leanin}, julia-in-lean};

  \def\y{-3.14}
  \node[lean, tiny, text width=2.55cm, anchor=west, inner sep=3.5pt] at (\xKind, \y) {\textbf{Source translator}};
  \covFull{\xInp}{\y}
  \covPart{\xDef}{\y}
  \covNone{\xSpc}{\y}
  \node[tiny, anchor=west, inner sep=0pt, text=black!85] at (\xGap, \y) {Translation--spec bridge};
  \miniBar{\y}{0.15}{origblue!80}
  \node[tiny, anchor=west, inner sep=0pt] at (\xBar+1.06, \y) {3/20};
  \node[tiny, anchor=west, inner sep=0pt, text=diffred] at (\xFail, \y) {\texttt{verified-fips}};

  \draw[black!35, dashed] (0, -3.56) -- (13.8, -3.56);
  \def\y{-3.98}
  \node[orig, tiny, text width=2.55cm, anchor=west, inner sep=3.5pt] at (\xKind, \y) {\textbf{\figorig{\diffo{} (this work)}}};
  \covFull{\xInp}{\y}
  \covFull{\xDef}{\y}
  \covFull{\xSpc}{\y}
  \node[tiny, anchor=west, inner sep=0pt, text=origblue!90!black] at (\xGap, \y) {Non-exec.\ / unpaired defs};
  \node[tiny, anchor=west, inner sep=0pt, text=origblue!90!black] at (\xBar, \y) {External audit};
  \node[tiny, anchor=west, inner sep=0pt, text=origblue!90!black] at (\xFail, \y) {148 errors found};

  \draw[black!35, line width=0.5pt] (0, -4.38) -- (13.8, -4.38);
  \covFull{0.18}{-4.66}
  \node[tiny, anchor=west, inner sep=0pt, text=black!75] at (0.38, -4.66) {Systematic in scope (formal for translator; PBT for \diffo{})};
  \covPart{6.65}{-4.66}
  \node[tiny, anchor=west, inner sep=0pt, text=black!75] at (6.85, -4.66) {Partial / author-chosen};
  \covNone{9.90}{-4.66}
  \node[tiny, anchor=west, inner sep=0pt, text=black!75] at (10.10, -4.66) {Uncovered / unlinked};
\end{tikzpicture}}
  \caption{Taxonomy of five kinds of transfer evidence in public formalizations versus \diffo{}. Circles encode coverage of broad inputs, all executable definitions and copies, and theorem links. \emph{Sample} counts repositories in our fixed-rule sample of 20 (\autoref{sec:evaluation}) carrying each kind at the tested commit (of 16 connected for differential tests), excluding unstructured source citations. Repositories may carry multiple kinds.}
  \label{fig:practice}
  \Description{A six-row visual taxonomy comparing prose statements, source-line citations, fixed vectors, project differential tests, and source translators against Diffo across input coverage, definition and copy coverage, specification linking, sample prevalence bars, and observed failure repositories.}
\end{figure}

\paragraph{Prevalence across public repositories}
Nine GitHub queries (up to 70 top-starred hits each across Lean verification, language, compiler, and multi-language terms) plus 15 seeds yielded 486 unique repositories before November 28, 2026. Screening metadata and up to 12 Lean files excluded math, tooling, benchmark, and non-Lean projects, leaving 279 software formalizations whose test suites we inspected statically at fixed commits.
Of the 279, 107 (38.4\%) contain some differential test (including non-Lean or internal comparisons), 79 (28.3\%) execute the Lean side, and 64 (22.9\%) compare final outcomes of named operations. Only 20 (7.2\%) run the original and executable Lean model together on shared inputs, and 8 more link them via saved vectors or traces.
Our separate fixed-rule sample of 20 repositories (\autoref{sec:evaluation}, 16 connected) shows the same pattern (\autoref{fig:practice}). Six carry differential tests against the original, nine carry fixed vectors, three use Aeneas~\citep{ho2022aeneas}, and four rely solely on prose.

\paragraph{Failure modes}
All five kinds of evidence and the proved theorems themselves leave transfer gaps in our audited repositories:
\begin{itemize}
  \item \textbf{Prose only.} Four sample repositories (\texttt{vdsi}, \texttt{csc2421-\allowbreak individual-\allowbreak project}, \texttt{right-byte}, and \texttt{lean\_\allowbreak milhouse}) link model and original solely in prose, with no translator, vectors, or differential tests (the last has no tests), establishing neither agreement nor pairing.
  \item \textbf{Translators.} \texttt{verified-fips-in-rust} translates Rust into Lean with Aeneas and writes a separate Lean specification. Its Rust SHA-1 implementation returns a wrong digest for every message with at least one padded block (including the empty message) because two state vectors swap roles across round groups. The Lean specification is right and the Aeneas output retains Rust's bug, yet Aeneas scalar primitives end in \texttt{sorry} (blocking execution) and the bridge lemma \texttt{SemanticEquiv.process} is also admitted with \texttt{sorry}, shifting transfer to an unproved bridge.
  \item \textbf{Source-line citations.} In julia-in-lean, \num{12396} definitions cite Julia source lines (including both \texttt{log2} copies) without checking agreement, leaving the second copy untested (\autoref{sec:intro}).
  \item \textbf{Fixed vectors.} Fixed vectors check only pre-selected inputs. \texttt{tensor-sieve} mirrors two Rust certificate witnesses in Lean, yet rejects another valid witness over $\mathbb{F}_{29}$ (36 points, genus~0, multiplicity~6) accepted by Rust and reverses prime factors on 715 of \num{1017} inputs.
  \item \textbf{Project differential tests.} Authored differential tests check only anticipated inputs and definitions. \texttt{lean4-partax} compares its parser with Lean's on 51 cases in CI and passes, yet carries model errors across 17 tested pairs (and 3 pairing-granularity discrepancies). \texttt{leanin} tests one nine-operation trace without a stop, missing a worker parked after stop against its specification, and julia-in-lean's \texttt{log2} test invokes only the proved copy.
  \item \textbf{Theorems themselves.} Proved theorems cover only author-selected definitions and preconditions, leaving helpers, duplicate copies, and unstated branches unconstrained (\autoref{sec:evaluation}).
\end{itemize}

\paragraph{Requirements for external auditing}
Across these practices, failures share three gaps:
\begin{enumerate*}[label=(\roman*)]
  \item none covers all executable definitions and broad inputs,
  \item none tracks multiple copies of a function, and
  \item none links discrepancies back to proved theorems.
\end{enumerate*}
An external audit must therefore pair every executable definition and copy, validate every harness against silent agreement, and classify each discrepancy against proved theorems (\autoref{sec:method}).

\section{\texorpdfstring{\diffo{}}{Diffo}: differential auditing of formalizations}\label{sec:method}

\diffo{} audits a finished formalization and its original at fixed commits without modifying either side, trusting either as an oracle, or consulting their authors.
It tests one uniform differential property for each paired original function $\orig$ and Lean definition $\copytested$:
\begin{equation}\label{eq:property}
  \forall x \in D.\ \orig(x) \same \copytested(x).
\end{equation}
Because property~\eqref{eq:property} has the same form everywhere, auditing needs no per-function specification and covers definitions lacking theorems.
\diffo{} executes four steps (\autoref{fig:overview}b): \emph{pairing}, \emph{harness construction}, \emph{property-based differential testing}, and \emph{explanation}.
The testing engine is language-independent because it sees only encoded values. The hard operational problems sit in the first two steps, where a missing pair or an agreement-masking harness fails silently.
We design both steps against silent failures.

\subsection{Pairing}\label{sec:pairing}

A \emph{pair} links an original function $\orig$, a Lean definition $\copytested$, an argument--outcome mapping, and recorded evidence of intent (that $\copytested$ models $\orig$, not that they agree).
Because several definitions can model one function, pairing yields a many-to-one relation rather than a bijection.
We start from executable Lean definitions rather than theorems, because theorem-driven selection misses faulty copies such as \texttt{log2\_64}.
A definition is pairable when plain data (numbers, text, lists, records) represent its inputs and outcomes, or when an operation sequence folds pure Lean state steps alongside imperative calls on a live original instance.

Pairing has an asymmetric error profile. Mismatched pairs produce immediate, visible discrepancies that an auditor notices, whereas missing pairs fail silently and hide bugs.
Four rules prevent silent omissions:
\begin{enumerate*}[label=(\roman*)]
  \item every compiled definition receives an explicit status,
  \item every pair records verifiable evidence,
  \item a pair is never dropped merely because both sides disagree, and
  \item accepting a pair triggers a search for other copies of $\orig$.
\end{enumerate*}
Three stages implement these rules (\autoref{fig:pairing}):

\begin{figure}[tb]
  \centering
  \resizebox{\linewidth}{!}{\begin{tikzpicture}[fig, nocand/.style={quiet, draw=none}]
  \foreach \x/\w/\n/\t in {0/4.95/1/Enumerate, 5.35/3.95/2/Propose, 9.7/4.15/3/Validate} {
    \node[head, anchor=west, inner sep=0pt] at (\x,0) {\n\enspace\t};
    \draw[black!60, line width=0.8pt] (\x,-0.25) -- ++(\w,0);
  }

  \node[lab, anchor=north west, inner sep=0pt, text width=4.9cm, align=left] at (0,-0.4)
    {Lean lists every definition of the compiled model, and each ends with one status.};
  \foreach \i/\d/\st/\sty in {
      0/{models $\orig$}/compared/{lean},
      1/{a second copy of $\orig$}/compared/{lean},
      2/{builds an input for a test}/support/{note},
      3/{runs inside a compared one}/reached/{note},
      4/{takes a function as input}/{left out: reason}/{quiet},
      5/{is a proposition or a type}/{not a candidate}/{nocand}} {
    \node[tiny, anchor=west, inner sep=0pt] at (0.15,-1.95-0.5*\i) {\d};
    \node[\sty, tiny, anchor=west, inner sep=2pt, minimum width=1.65cm, align=center] at (3.15,-1.95-0.5*\i) {\st};
  }
  \node[lab, anchor=west, inner sep=0pt] at (0.15,-1.45) {A definition that \dots};
  \node[lab, anchor=west, inner sep=0pt] at (3.15,-1.45) {has the status};
  \draw[leanochre, rounded corners=2pt] (0,-1.15) rectangle (4.95,-4.75);

  \node[lab, anchor=north west, inner sep=0pt, text width=3.9cm, align=left] at (5.35,-0.4)
    {Candidates with their evidence, the strongest kind first.};
  \node[box, tiny, text width=3.65cm, anchor=north west] (e1) at (5.35,-1.15)
    {\textbf{Citation or table.} The model cites the source, or the project lists its counterparts};
  \node[box, tiny, text width=3.65cm, anchor=north west] (e2) at ($(e1.south west)+(0,-0.12)$)
    {\textbf{Names and types}};
  \node[box, tiny, text width=3.65cm, anchor=north west] (e3) at ($(e2.south west)+(0,-0.12)$)
    {\textbf{Agent.} It reads both bodies and quotes a line from each side; a script checks the quotes};
  \node[lean, tiny, text width=3.65cm, anchor=north west] (cand) at ($(e3.south west)+(0,-0.3)$)
    {candidate pair $(\orig, \copytested)$, the arguments that correspond, the evidence};
  \draw[flow] (e3.south) -- (cand.north);

  \node[lab, anchor=north west, inner sep=0pt, text width=4.1cm, align=left] at (9.7,-0.4)
    {Checks that never ask whether the two sides agree.};
  \node[box, tiny, text width=3.85cm, anchor=north west] (val) at (9.7,-1.15)
    {\faCheck~both functions exist\\ \faCheck~the types fit\\ \faCheck~the original runs the named function\\ \faCheck~a short trial run: swapped arguments, wrong conversions};
  \node[lean, tiny, text width=1.55cm, anchor=north west, align=center] (acc) at ($(val.south west)+(0,-0.35)$) {\textbf{accepted}\\ pair record};
  \node[diff, tiny, text width=1.85cm, anchor=north east, align=center] (rev) at ($(val.south east)+(0,-0.35)$) {differs on almost every input:\\ \textbf{review}, never dropped};
  \draw[flow] (val.south -| acc.north) -- (acc.north);
  \draw[flow] (val.south -| rev.north) -- (rev.north);

  \draw[flow] (4.95,-2.8) -- (5.35,-2.8);
  \draw[flow] (cand.east) -- ++(0.3,0) |- (val.west);
  \coordinate (loop) at ($(cand.south)+(0,-0.4)$);
  \draw[flow, draw=leanochre, rounded corners=3pt] (acc.south) -- (acc.south |- loop) -- node[lab, below, text=leanochre!78!black] {for an accepted pair, look for the other copies of $\orig$} (loop) -- (cand.south);

  \coordinate (band) at (0,-6.75);
  \node[note, tiny, text width=6.45cm, anchor=north west] at (band)
    {\textbf{A mismatched pair is visible.} Two functions that were never meant to agree differ on many inputs, so an auditor inspects the pair.};
  \node[note, tiny, text width=6.45cm, anchor=north east, draw=black!70, line width=0.8pt] at ($(band)+(13.85,0)$)
    {\textbf{A missing pair is silent.} An error in an unpaired definition gives no signal. The list of definitions therefore has to be complete, and each one left out needs a reason.};
\end{tikzpicture}}
  \caption{Pairing in three stages. Each row of stage~1 shows one kind of definition and its assigned status. A dashed status marks a definition that no test executes.}
  \label{fig:pairing}
  \Description{Three stages in a row: Enumerate assigns every compiled model definition one status, Propose collects candidate pairs with evidence, and Validate checks existence, types, dispatch, and a trial run without dropping disagreeing pairs. Two boxes below contrast visible mismatched pairs with silent missing pairs.}
\end{figure}
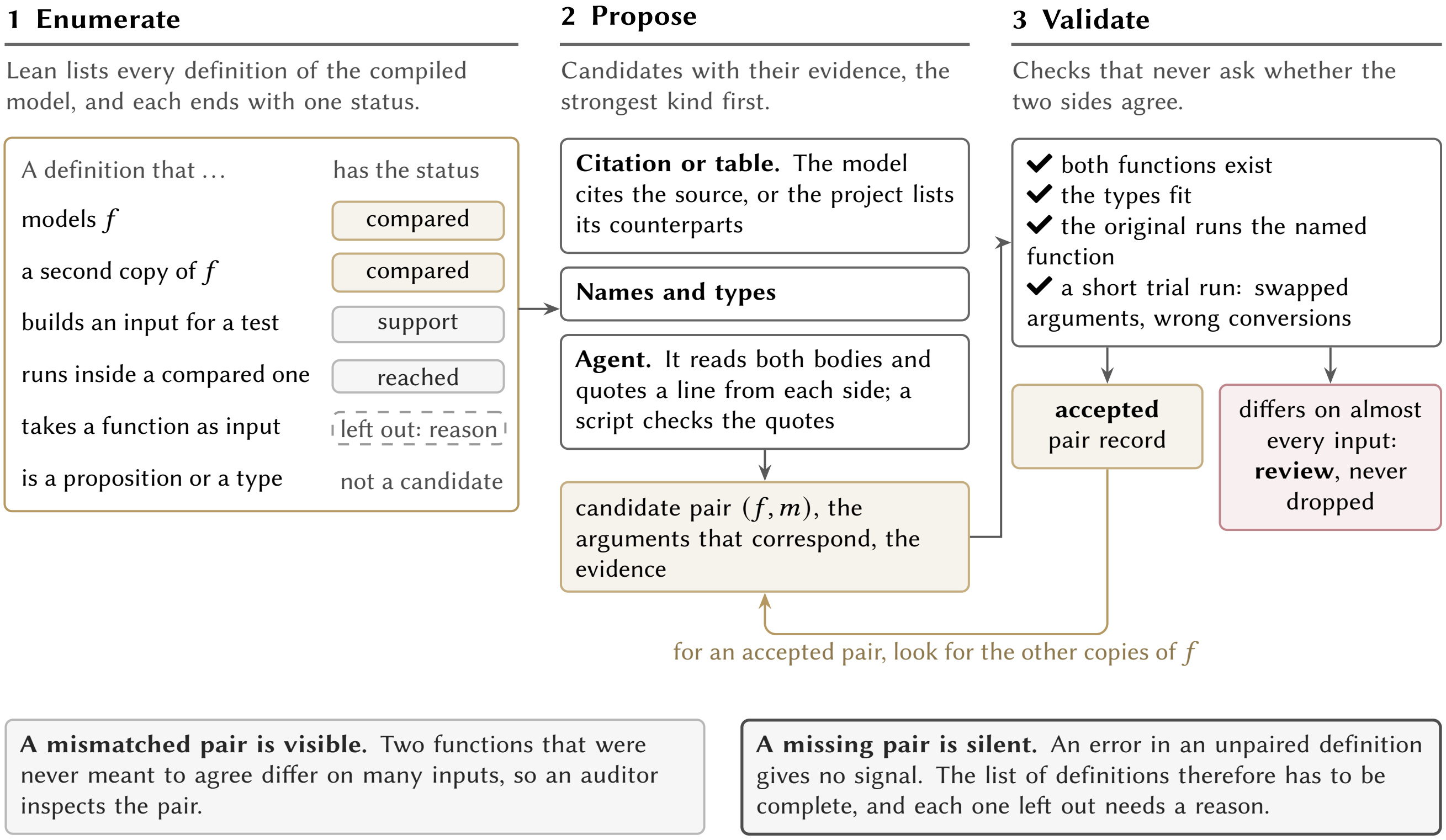
\begin{itemize}
  \item \textbf{Enumerate.} Lean queries its compiled environment directly for every definition and type, avoiding source parsing. After filtering propositions, types, and non-executable definitions, each remaining definition ends pairing with one status: \emph{compared} with an original call, \emph{support} (builds inputs or reads state), \emph{reached} inside a compared call (via Lean definition references), or \emph{left out} with a stated reason.
  \item \textbf{Propose.} Deterministic extractors first collect source citations or project mapping tables and match names and types. For remaining definitions, a coding agent reads both bodies and quotes one line per side that a script verifies verbatim against the pinned checkouts.
  \item \textbf{Validate.} Static and host-runtime checks verify symbol existence, type compatibility, and dispatch where supported (e.g., querying Julia's method table). Once drivers are wired, a brief trial run catches swapped arguments or encoding errors. A pair disagreeing on almost every input is flagged for review rather than removed.
\end{itemize}

\subsection{Harness construction}\label{sec:harness}

\begin{figure}[tb]
  \centering
  \resizebox{\linewidth}{!}{\begin{tikzpicture}[fig]
  \node[box, text width=2.5cm, anchor=west] (gen) at (0.2,-1.1)
    {\textbf{Generator}\\ {\scriptsize draws inputs and declares each restriction with its source}};

  \node[orig, text width=3.2cm, anchor=west] (df) at (3.95,-0.55)
    {\textbf{\figorig{Driver of the original}}\\ {\scriptsize decode\ $\rightarrow$\ call $\orig$\ $\rightarrow$\ encode}};
  \node[lean, text width=3.2cm, anchor=west] (dm) at (3.95,-1.65)
    {\textbf{\figlean{Driver of the model}}\\ {\scriptsize decode\ $\rightarrow$\ call $\copytested$\ $\rightarrow$\ encode}};

  \node[box, text width=2.3cm, anchor=west] (pol) at (8.6,-1.1)
    {\textbf{Comparison policy $\same$}\\ {\scriptsize exact equality; each deviation is stated}};

  \node[note, tiny, anchor=west, minimum width=1.7cm, align=center] (agree) at (12.1,-0.65) {agreement};
  \node[diff, tiny, anchor=west, minimum width=1.7cm, align=center] (disc) at (12.1,-1.55) {\textbf{discrepancy}};

  \coordinate (split) at ($(gen.east)+(0.35,0)$);
  \draw[draw=black!75] (gen.east) -- node[lab, above] {$x$} (split);
  \draw[flow] (split) |- (df.west);
  \draw[flow] (split) |- (dm.west);
  \draw[flow, draw=origblue] (df.east) -- node[lab, above, text=origblue] {$\orig(x)$} (df.east -| pol.west);
  \draw[flow, draw=leanochre] (dm.east) -- node[lab, below, text=leanochre!78!black] {$\copytested(x)$} (dm.east -| pol.west);
  \draw[flow] (pol.east) -- ++(0.3,0) |- (agree.west);
  \draw[flow] (pol.east) -- ++(0.3,0) |- (disc.west);

  \node[lab, anchor=north west, inner sep=0pt, text width=11.0cm, align=left] at (0.2,-2.3)
    {The parts exchange one JSON message per line. An outcome is a value, an error, or a refusal.\\ A crash, a timeout, or an invalid message is an \emph{incident}: it gives no outcome, and the input is left out.};

  \draw[black!45, dashed, rounded corners=3pt] (0,0.1) rectangle (11.6,-3.05);
  \node[lab, anchor=south west, inner sep=1pt] at (0,0.12) {\textbf{Harness of one pair}: an agent writes it, and a script generates the parts that follow from the types};

  \node[box, tiny, text width=4.2cm, anchor=north west] (c1) at (0,-3.55)
    {\textbf{Is the harness correct?}\\[1pt]
     1\enspace both drivers build and respond\\
     2\enspace round trip: a value comes back unchanged\\
     3\enspace determinism: the same outcome again, in another order and in a fresh process\\
     4\enspace upstream examples: the results of the original's own tests};
  \node[box, tiny, text width=4.2cm, anchor=north west, draw=diffred, line width=0.8pt] (c2) at ($(c1.north east)+(0.3,0)$)
    {\textbf{Can it show a discrepancy?}\\[1pt]
     5\enspace real targets: each driver calls $\orig$ or $\copytested$, not a copy or its own code\\
     6\enspace real comparisons: both sides reach the function on a stated share of the inputs\\
     7\enspace planted errors: a small error in a copy of the Lean side is reported};
  \node[lean, tiny, text width=1.6cm, anchor=north west, align=center] (ok) at ($(c2.north east)+(0.5,0)$) {all pass:\\ \textbf{accepted}};
  \node[quiet, tiny, text width=3.5cm, anchor=south west] (fix) at ($(c2.south east)+(0.5,0)$)
    {a check fails: the agent gets the failure and repairs the harness. It never sees the planted errors.};
  \draw[flow] (c2.east |- ok.west) -- (ok.west);
  \draw[flow] (c2.east |- fix.west) -- (fix.west);
  \draw[flow, draw=black!55, rounded corners=3pt] (fix.north -| 12.9,0) -- (12.9,-2.55) -- (11.6,-2.55);
  \draw[flow, draw=black!55] (2.2,-3.05) -- (2.2,-3.55);
  \draw[flow, draw=black!55] (7.0,-3.05) -- (7.0,-3.55);
\end{tikzpicture}}
  \caption{A harness and its seven acceptance checks. The dashed frame encloses one pair's harness, and the crimson frame marks checks that fail if a harness hides discrepancies.}
  \label{fig:harness}
  \Description{A generator feeds an input to the original driver and the Lean driver; outcomes enter the comparison policy. Below, four checks test harness correctness and three test discrepancy sensitivity, feeding failures back to the agent without revealing planted errors.}
\end{figure}
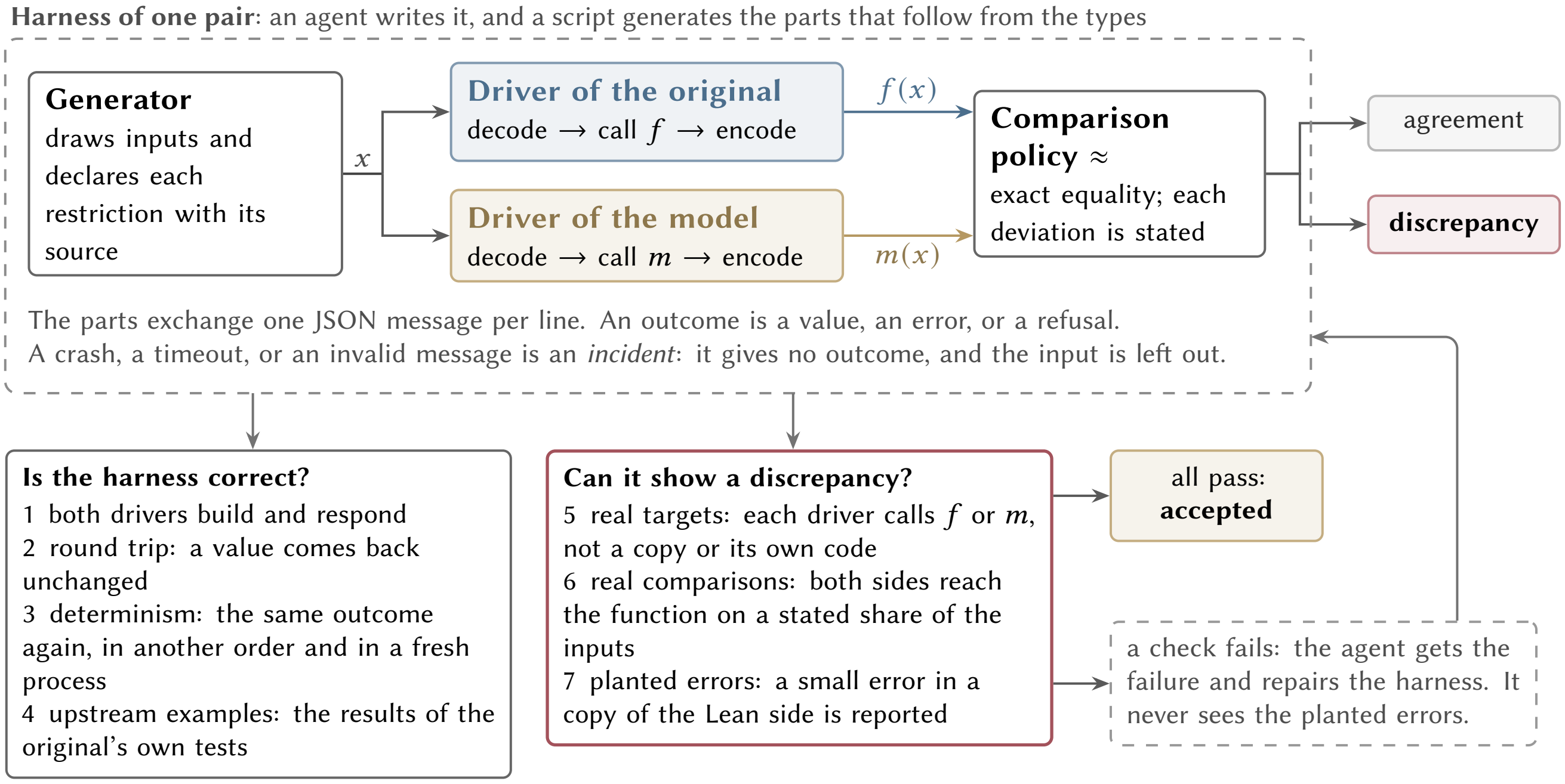

A \emph{harness} comprises two \emph{drivers}, a \emph{generator}, and a comparison policy (\autoref{fig:harness}).
Each driver decodes an input, calls one unmodified side, and encodes the outcome. The generator draws inputs and declares domain restrictions.
A coding agent writes project-specific harnesses~\citep{lyu2024promptfuzz}, while a script generates type-driven drivers automatically when structured source citations exist.

\paragraph{Messages, domains, and policies}
Drivers and generators run as separate processes exchanging one canonical JSON message per line (decimal text for arbitrary-precision integers, exact bit patterns for floats), keeping the engine language- and prover-agnostic and preventing transit distortion.
Outcomes are values, documented or modeled \emph{errors}, or \emph{refusals}. Crashes, timeouts, or malformed messages log an \emph{incident}, restart the process, and exclude the input so driver faults never impersonate discrepancies.
The original, not a Lean precondition, decides input validity so overly strong Lean preconditions cannot hide themselves.
Each generator restriction cites its source (code-enforced, documented, or size limit), and documented-precondition violations are tracked apart rather than counted as agreements.
Comparison defaults to exact equality with every relaxation declared (e.g., equating NaNs and matching exception classes in julia-in-lean).

\paragraph{Seven acceptance checks}
False discrepancies from buggy harnesses are caught by independent replay, whereas harnesses that mask disagreements fail silently.
\diffo{} therefore accepts a harness only after seven checks (\autoref{fig:harness}). Four checks verify correctness:
\begin{enumerate*}[label=(\arabic*)]
  \item both drivers build and respond;
  \item tagged values round-trip via an \texttt{echo} codec request (\num{1000}--\num{2000}+ probes per driver);
  \item outcomes match byte-for-byte across three passes (forward order, reverse order, and a fresh process); and
  \item drivers match expected results from upstream tests whose quoted lines exist in the pinned checkout.
\end{enumerate*}
Three further checks verify discrepancy sensitivity:
\begin{enumerate*}[label=(\arabic*),resume]
  \item each driver invokes unmodified $\orig$ or $\copytested$ (verified via Lean definition references and original runtime traces or coverage);
  \item both sides execute the target (without short-circuiting on refusals or preconditions) on a stated share of inputs; and
  \item where single-operator, constant, or branch edits yield type-valid answer-changing mutants in proof-stripped Lean definitions, the harness kills $\ge 95\%$ (else checks~(4)--(6) apply).
\end{enumerate*}
Failed checks return repair diagnostics to the agent without exposing planted mutations.

\subsection{Property-based differential testing}\label{sec:testing}

\begin{figure}[tb]
  \centering
  \resizebox{\linewidth}{!}{\begin{tikzpicture}[fig]
  \node[box, text width=2.75cm, anchor=north west] (in) at (0,0)
    {\textbf{Inputs}\\[1pt]
     {\scriptsize 1\enspace boundary values\\
      2\enspace random values: the size is drawn first, and the seed fixes the run\\[2pt]
      \color{black!65} Every input, if the pair has few. A list of operations for code with state.}};

  \node[orig, anchor=north west, minimum width=1.2cm, align=center] (rf) at (3.65,-0.4) {$\orig(x)$};
  \node[lean, anchor=north west, minimum width=1.2cm, align=center] (rm) at (3.65,-1.75) {$\copytested(x)$};
  \coordinate (split) at (3.35,-1.4);
  \coordinate (join) at (5.15,-1.4);
  \draw[draw=black!75] (in.east |- split) -- node[lab, above] {$x$} (split);
  \draw[flow] (split) |- (rf.west);
  \draw[flow] (split) |- (rm.west);
  \draw[draw=origblue] (rf.east) -| (join);
  \draw[draw=leanochre] (rm.east) -| (join);

  \def\vx{6.3}\def\vy{-0.35}\def\cw{2.3}\def\ch{1.05}
  \draw[flow] (join) -- (\vx-0.6,-1.4);
  \node[lab, anchor=south, text=leanochre!78!black] at (\vx+0.5*\cw,\vy) {model returns};
  \node[lab, anchor=south, text=leanochre!78!black] at (\vx+1.5*\cw,\vy) {model refuses $x$};
  \node[lab, anchor=south, rotate=90, text=origblue, align=center] at (\vx,\vy-0.5*\ch) {original\\ returns};
  \node[lab, anchor=south, rotate=90, text=origblue, align=center] at (\vx,\vy-1.5*\ch) {original\\ refuses $x$};
  \node[box, tiny, rounded corners=0pt, minimum width=\cw cm, minimum height=\ch cm, text width=2.0cm, align=center, anchor=north west] at (\vx,\vy)
    {equal: agreement\\ unequal: \figdiff{\textbf{discrepancy}}};
  \node[diff, tiny, rounded corners=0pt, minimum width=\cw cm, minimum height=\ch cm, text width=2.0cm, align=center, anchor=north west] at (\vx+\cw,\vy)
    {\textbf{discrepancy}};
  \node[diff, tiny, rounded corners=0pt, minimum width=\cw cm, minimum height=\ch cm, text width=2.0cm, align=center, anchor=north west] at (\vx,\vy-\ch)
    {\textbf{discrepancy}};
  \node[box, tiny, rounded corners=0pt, minimum width=\cw cm, minimum height=\ch cm, text width=2.0cm, align=center, anchor=north west] at (\vx+\cw,\vy-\ch)
    {agreement};
  \node[lab, anchor=north west, inner sep=0pt, text width=4.6cm, align=left] at (\vx,\vy-2*\ch-0.1)
    {An incident has no verdict. The run continues after a discrepancy.};

  \node[box, tiny, text width=2.2cm, anchor=north west] (grp) at (11.35,0)
    {\textbf{Group} by refusal side, outcome kind on each side, and first differing position};
  \node[box, tiny, text width=2.2cm, anchor=north west] (red) at ($(grp.south west)+(0,-0.3)$)
    {\textbf{Reduce} the smallest input of each group};
  \node[diff, tiny, text width=2.2cm, anchor=north west, align=center] (out) at ($(red.south west)+(0,-0.3)$)
    {\textbf{reduced discrepancies}};
  \draw[flow, draw=diffred] (\vx+2*\cw,\vy-0.5*\ch) -- (\vx+2*\cw,\vy-0.5*\ch -| grp.west);
  \draw[flow] (grp.south) -- (red.north);
  \draw[flow] (red.south) -- (out.north);

  \node[note, tiny, text width=13.35cm, anchor=north west] (pl) at (0,-4.1)
    {\textbf{What does a run without a discrepancy say?} We plant errors: we copy the Lean definitions, change one operator, constant, or branch, and count the changed copies that the same inputs tell apart from the model. The changes that the inputs miss show which inputs the generator lacks.};
  \draw[flow, draw=black!55] (1.5,-4.1) -- node[lab, right] {improve the generator} (in.south -| 1.5,0);
\end{tikzpicture}}
  \caption{Property-based differential testing of one harness. The grid gives the verdict on an input $x$ from what each side does with it.}
  \label{fig:testing}
  \Description{Inputs, first boundary values and then random values, run on the original and on the model. A two-by-two grid gives the verdict: a discrepancy if the outcomes are unequal or if exactly one side refuses the input. Discrepancies are grouped and the smallest input of each group is reduced. A box below describes planted errors, whose missed changes improve the generator.}
\end{figure}
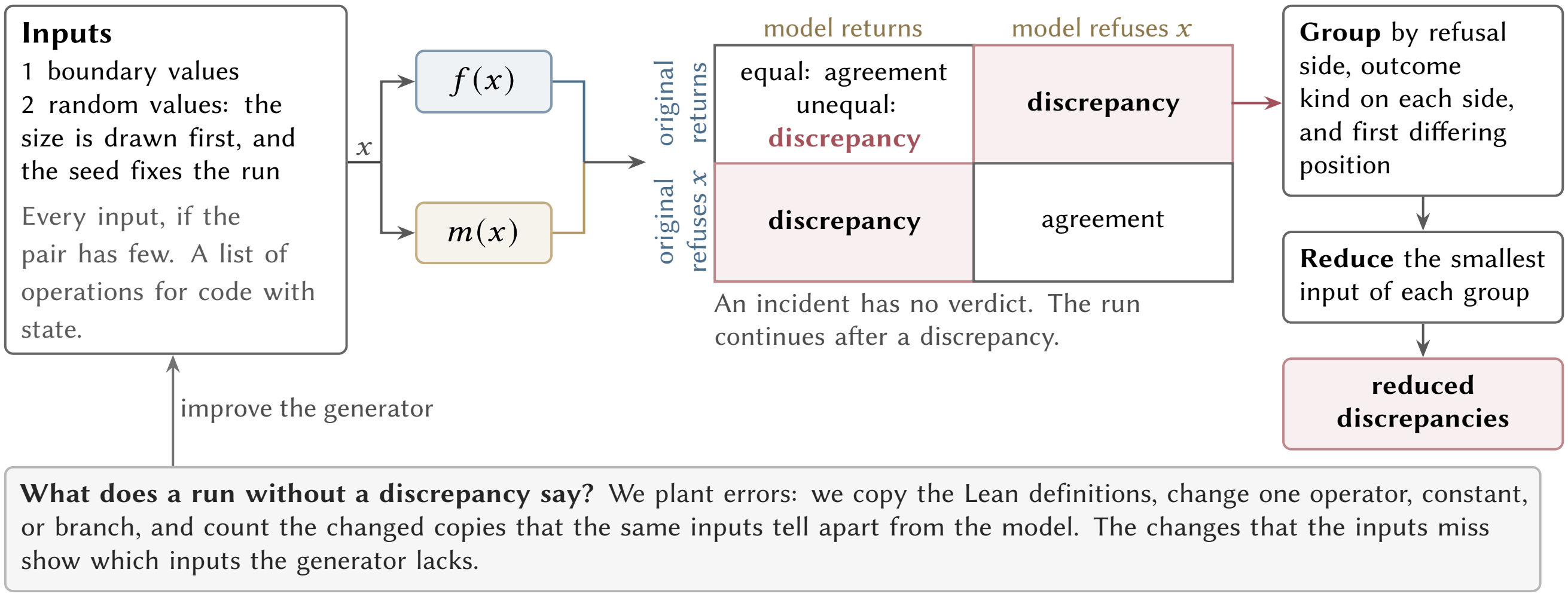

The engine runs accepted harnesses without human or LLM intervention (\autoref{fig:testing}).

Unlike standard property-based testing, \diffo{} compares acceptance directly. An input refused by only one side is a discrepancy, because it can witness a theorem that leaves that input out.
The engine runs boundary values before seeded random inputs, exhausting small finite domains directly.
Generators draw value \emph{sizes} before values (covering varied bit widths and subnormal floats) and seed constants from the original's source. Stateful targets run operation sequences emitting post-step observations (returns and state fields) to pinpoint the first diverging step.
The Rust engine groups discrepancies by refusal side, outcome kind, and first differing position, then reduces each group's smallest input over its canonical JSON encoding (shrinking integers toward zero and shortening lists and strings within the group).
Encoded-value reduction is language- and generator-agnostic, though it can stop at larger inputs than internal reduction over random choices~\citep{maciver2020reduction}.
For clean runs, mutation analysis~\citep{jia2011mutation} reuses proof-stripped Lean copies, planting single operator, constant, or branch mutations to measure sensitivity and refine generators.

\subsection{Explanation and implementation}\label{sec:explanation}

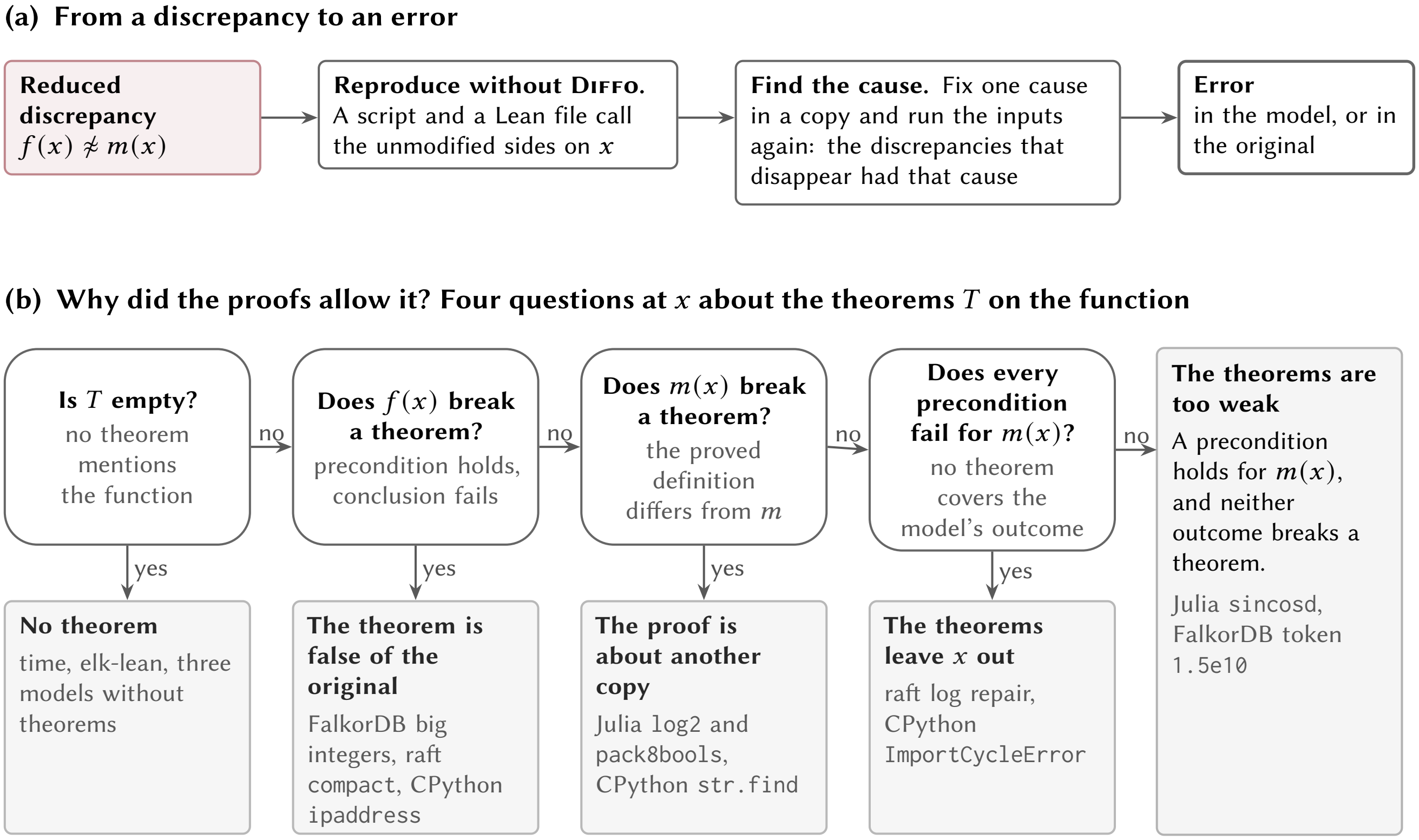
\begin{figure}[tb]
  \centering
  \resizebox{\linewidth}{!}{\begin{tikzpicture}[fig]
  \node[head, anchor=west, inner sep=0pt] at (0,0) {(a)\enspace From a discrepancy to an error};
  \node[diff, tiny, text width=2.2cm, anchor=north west] (d) at (0,-0.4)
    {\textbf{Reduced discrepancy}\\ $\orig(x) \not\same \copytested(x)$};
  \node[box, tiny, text width=3.2cm, anchor=north west] (rep) at (3.05,-0.4)
    {\textbf{Reproduce without \diffo{}.} A script and a Lean file call the unmodified sides on $x$};
  \node[box, tiny, text width=3.45cm, anchor=north west] (cause) at (7.1,-0.4)
    {\textbf{Find the cause.} Fix one cause in a copy and run the inputs again: the discrepancies that disappear had that cause};
  \node[box, tiny, text width=2.0cm, anchor=north west, line width=0.8pt] (err) at (11.4,-0.4)
    {\textbf{Error}\\ in the model, or in the original};
  \draw[flow] (d.east) -- (d.east -| rep.west);
  \draw[flow] (d.east -| rep.east) -- (d.east -| cause.west);
  \draw[flow] (d.east -| cause.east) -- (d.east -| err.west);

  \coordinate (q0) at (0,-2.75);
  \node[head, anchor=west, inner sep=0pt] at (q0) {(b)\enspace Why did the proofs allow it? Four questions at $x$ about the theorems $\thms$ on the function};

  \foreach \i/\q/\sub/\reason/\cases/\sty in {
      1/{Is $\thms$ empty?}/{no theorem mentions the function}/{No theorem}/{time, elk-lean, three models without theorems}/box,
      2/{Does $\orig(x)$ break a theorem?}/{precondition holds, conclusion fails}/{The theorem is false of the original}/{FalkorDB big integers, raft \texttt{compact}, CPython \texttt{ipaddress}}/orig,
      3/{Does $\copytested(x)$ break a theorem?}/{the proved definition differs from $\copytested$}/{The proof is about another copy}/{Julia \texttt{log2} and \texttt{pack8bools}, CPython \texttt{str.find}}/lean,
      4/{Does every precondition fail for $\copytested(x)$?}/{no theorem covers the model's outcome}/{The theorems leave $x$ out}/{raft log repair, CPython \texttt{ImportCycleError}}/box} {
    \pgfmathsetmacro{\x}{(\i-1)*2.8}
    \node[\sty, ask, tiny, text width=2.1cm, minimum height=1.9cm, anchor=north west] (q\i) at ($(q0)+(\x,-0.45)$)
      {\textbf{\q}\\[1pt] {\color{black!65}\sub}};
    \node[note, tiny, text width=2.1cm, anchor=north west] (r\i) at ($(q0)+(\x,-2.9)$)
      {\parbox[t][6.7\baselineskip][t]{2.1cm}{\raggedright\textbf{\reason}\\[2pt] {\color{black!65}\cases}}};
    \draw[flow] (q\i.south) -- node[lab, right] {yes} (r\i.north);
  }
  \path[draw=black!30, fill=black!4, rounded corners=2pt] ($(q0)+(11.2,-0.45)$) rectangle ($(r1.south -| 0,0)+(13.58,0)$);
  \node[tiny, text width=2.1cm, inner sep=4pt, align=left, anchor=north west] (r5) at ($(q0)+(11.2,-0.45)$)
    {\raggedright\hyphenpenalty 10000\relax\textbf{The theorems are too weak}\\[2pt] A precondition holds for $\copytested(x)$, and neither outcome breaks a theorem.\\[3pt] {\color{black!65}Julia \texttt{sincosd}, FalkorDB token \texttt{1.5e10}}};
  \foreach \a/\b in {1/2, 2/3, 3/4} {
    \draw[flow] (q\a.east) -- node[lab, above] {no} (q\b.west);
  }
  \draw[flow] (q4.east) -- node[lab, above] {no} (q4.east -| r5.west);
\end{tikzpicture}}
  \caption{Explanation. (a)~From a reduced discrepancy to an error. (b)~The four questions in order. Below each question is the reason that a ``yes'' names, and the gray text names cases from \autoref{tab:cases}.}
  \label{fig:explanation}
  \Description{The first panel shows a reduced discrepancy that is reproduced without Diffo, traced to a cause, and assigned to the model or the original. The second panel shows four yes-or-no questions in a row. A yes leads to one of four reasons: no theorem, the theorem is false of the original, the proof is about another copy, or the theorems leave the input out. Four answers of no lead to the fifth reason, that the theorems are too weak.}
\end{figure}

To confirm an error (\autoref{fig:explanation}a), a standalone script in the original's language and a standalone Lean file replay the reduced input on unmodified repositories without \diffo{}, eliminating harness artifacts.
We trace each root cause via documentation, source, and upstream tests, grouping discrepancies fixed by one single-cause patch into one error, and evaluate the four questions of \autoref{sec:problem} against $\thms$ (\autoref{fig:explanation}b). An automated auditor instantiates author-written theorems naming $\copytested$ at $x$ to emit Lean-checked classifications where decidable (such as \autoref{fig:tested-log2}), while manual review resolves multi-call, uninstantiated, and cross-type sibling-copy proofs.

\diffo{}'s core comprises \num{13092} lines of Rust (with tests) managing drivers, comparing outcomes, reducing inputs, and recording findings. A Python library (using Hypothesis~\citep{maciver2019hypothesis}) supports generators, and a shared Lean codec converts messages.
Standalone replay keeps LLM-generated pairs and drivers outside the trusted computing base.

\needspace{8\baselineskip}
\section{Evaluation}\label{sec:evaluation}

We evaluate our framework and \diffo{} through four research questions:
\begin{description}
  \item[RQ1] How often does a public Lean model disagree with its original?
  \item[RQ2] Why did the proved theorems not prevent these errors?
  \item[RQ3] Why did the projects' own tests miss the errors, and what do our pairs and harnesses cover?
  \item[RQ4] What does finding errors take: pairing, harnesses, input sophistication, time, or cost?
\end{description}

\subsection{Experimental setup}

\paragraph{Two datasets of models}
We evaluated two complementary sets of public Lean formalizations.
First, we selected 14 models by hand across eight languages (\autoref{tab:models}) for deep auditing across diverse source languages, repository scales, and formalization styles, including multi-language repositories such as FalkorDB that a Lean-primary query misses. We fixed the repository list, commits, and counting rules before testing.

\begin{table}[tb]
  \centering
  \small
  \caption{The 14 hand-picked Lean models. \emph{Agent} marks a disclosed agent signal (\authAgent{}: explicit statement, agent config, or agent/bot commits) vs.\ none (\authNone{}). \emph{Agree/Run} counts units matching on every input over tested units. \emph{Inputs} is in millions (M). \emph{Lines} counts driver and generator code (generated for julia-in-lean). $^{*}$Shared by both lz-string models. $^{\dagger}$Plus \num{3291} lines of mostly generated Go.}
  \label{tab:models}
  \setlength{\tabcolsep}{6.5pt}
\begin{tabular}{ll c rrr rr}
  \toprule
  & & & & & & \multicolumn{2}{c}{Errors} \\
  \cmidrule(lr){7-8}
  Lean model & Original & Agent & Agree/Run & Inputs & Lines & Model & Orig. \\
  \midrule
  julia-in-lean~\citep{juliainlean} & Julia stdlib & \authAgent & 453/462 & 34.4M & -- & 3 & 0 \\
  time~\citep{leantime} & Haskell \texttt{time} & \authNone & 34/46 & 4.3M & 201 & 11 & 0 \\
  FalkorDB \texttt{proofs/}~\citep{falkordb} & FalkorDB (Rust) & \authAgent & 255/267 & 26.7M & \num{6649} & 2 & 3 \\
  raft-lean-squad~\citep{raftleansquad} & Rust \texttt{raft} & \authAgent & 39/47 & 4.7M & \num{1000} & 5 & 0 \\
  lean-jinja2~\citep{leanjinja2} & Jinja2 (Python) & \authAgent & 67/138 & 13.8M & 641 & 22 & 1 \\
  lz-string~\citep{lzstringboisgera} & JS lz-string & \authAgent & 10/10 & 1.0M & 135$^{*}$ & 0 & 0 \\
  lzstring-lean~\citep{lzstringlean} & JS lz-string & \authNone & 7/8 & 0.8M & 135$^{*}$ & 1 & 0 \\
  lean-multipart~\citep{leanmultipart} & python-multipart & \authAgent & 14/19 & 1.9M & 652 & 1 & 0 \\
  go-formalization~\citep{goformalization} & Go stdlib & \authAgent & 622/622 & 62.3M & \num{2151}$^{\dagger}$ & 0 & 0 \\
  term-rewriting-lean~\citep{termrewritinglean} & Haskell \texttt{term-rewr.} & \authAgent & 100/109 & 10.9M & 587 & 3 & 0 \\
  cborg~\citep{leancborg} & Haskell \texttt{cborg} & \authNone & 65/164 & 16.5M & 696 & 2 & 2 \\
  elk-lean~\citep{elklean} & Eclipse ELK (Java) & \authAgent & 189/249 & 24.9M & \num{2839} & 29 & 2 \\
  python-formalization~\citep{pythonformalization} & CPython (C/Py) & \authAgent & 856/877 & 87.7M & \num{5855} & 7 & 0 \\
  lean-yjs~\citep{leanyjs} & Yjs (JS) & \authAgent & 7/10 & 1.0M & 269 & 0 & 0 \\
  \midrule
  Total (14 models) & 8 languages & & \num{2718}/\num{3028} & 291.0M & & 86 & 8 \\
  \bottomrule
\end{tabular}

\end{table}

Second, to measure a population error rate and run unattended ablations on unseen repositories before reporting any errors, we drew 20 repositories by a rule fixed before listing any repository (\autoref{tab:sample}).
On December 5, 2026, we listed all \num{28781} public non-fork GitHub repositories with Lean as their primary language, excluded 24 previously inspected or author repositories (including the 13 Lean-primary hand-picked models, leaving \num{28757}), and ordered the frame by the SHA-256 hash of a fixed prefix and repository name.
A repository was eligible if static inspection (without building or running code) of its metadata, README, and up to six Lean files showed
\begin{enumerate*}[label=(\roman*)]
  \item an executable Lean definition,
  \item a stated concrete program as original,
  \item a public Linux-runnable original with a fixable version, and
  \item a plain-data or state-sequence operation.
\end{enumerate*}
One coding agent screened sequentially. A second agent from another vendor independently audited every accepted repository and every tenth rejected one without seeing the first verdict.
Screening ran through position 312 (stopping once at least 300 repositories were screened with 20 unanimous accepts). After a human adjudicated the 14 screener disagreements from their summaries, 30 of the first 300 repositories were eligible, and we took the first 20 in draw order without replacing repositories that later failed to connect.
We call a repository \emph{connected} once \diffo{} produces at least one accepted pair and a validated harness passing all applicable acceptance checks (\autoref{sec:harness}) so both unmodified sides run on shared inputs.
We mark repositories that show a disclosed agent signal at the tested commit (an explicit statement, an agent config, or agent/bot commits in the last 100 commits) in \autoref{tab:models} and \autoref{tab:sample}.

\paragraph{Execution protocol}
All runs used one dual-socket 80-thread Intel Xeon Gold 6230 (\qty{2.10}{\giga\hertz}) machine with \qty{692}{GiB} RAM running Ubuntu~24.04.5~LTS with recorded seeds. Each testable function, definition--type pair, or operation sequence is one \emph{unit}.
For the 13 hand-picked models (up to four hours of connection work, with partial connections for FalkorDB, go-formalization, and python-formalization), \diffo{} ran boundary values plus \num{100000} random inputs per unit. For julia-in-lean, it ran exhaustively up to \num{65536} inputs and otherwise ran up to \num{4000} boundary and \num{2000} random inputs.
For each sample repository, one unattended agent had four hours to run the frozen \autoref{sec:method} pipeline, followed by \num{1000} random inputs plus domain seeds per unit.
We ran each unattended agent (both the \diffo{} pipeline and the RQ4 ablations) as headless \texttt{codex-cli} (0.174.0, \texttt{gpt-6.2-sol}, \texttt{xhigh} reasoning effort) inside its network-isolated \texttt{workspace-write} sandbox with \texttt{approval\_policy="never"}. Under this policy, commands inside the sandbox executed without human approval, while commands attempting to leave the sandbox or access the network failed immediately without escalation.
In julia-in-lean, structured source-line citations generated all \num{4125} pairs directly. On the other 13 hand-picked audits, we applied the finalized \autoref{sec:method} gates and executed a blind pass (\num{100000} inputs, fresh seeds) on newly surfaced pairs of time and raft-lean-squad.
Standalone replay verified every counted error on unmodified code without \diffo{}.

\begin{table}[tb]
  \centering
  \small
  \caption{The 20 fixed-rule sample Lean models, in draw order. \emph{Agent} icons match \autoref{tab:models}. \emph{Pairs} reports accepted pairs over candidates. \emph{Inputs} is in thousands (k). \emph{Faulty} counts faulty over tested units. \emph{Errors} counts distinct root-cause errors on the model and original sides. $^{\dagger}$Four VM bugs span three units. $^{*}$All discrepancies documented.}
  \label{tab:sample}
  \setlength{\tabcolsep}{6.5pt}
\begin{tabular}{ll c rrr rr}
  \toprule
  & & & & & & \multicolumn{2}{c}{Errors} \\
  \cmidrule(lr){7-8}
  Lean model & Original & Agent & Pairs & Inputs & Faulty & Model & Orig. \\
  \midrule
  verified-fips-in-rust~\citep{verifiedfipsinrust} & Rust SHA-1 \& AES & \authNone & 178/267 & 68.0k & 4/66 & 0 & 1 \\
  vdsi~\citep{vdsi} & node 0.1.0 & \authAgent & 0/24 & 0 & \multicolumn{3}{c}{\emph{no pair}} \\
  leanin~\citep{leanin} & LeanIn 0.7.0 & \authAgent & 37/73 & 33.1k & 1/32 & 1 & 0 \\
  csc2421-individual-project~\citep{csc2421project} & dyadic Alg.\ 3 & \authNone & 21/239 & 2.3k & 0/2 & 0 & 0 \\
  logic-lineages-papers~\citep{logiclineagespapers} & R1 ordinal calc. & \authAgent & 16/51 & 19.0k & 0/16 & 0 & 0 \\
  LeanPi~\citep{leanpi} & Pi agent 1.5.2 & \authAgent & 135/371 & 87.2k & 34/75 & 29 & 1 \\
  queen-domination~\citep{queendomination} & Python pipeline & \authAgent & 56/418 & 56.1k & 0/53 & 0 & 0 \\
  writ~\citep{writ} & Writ 0.2.0-prev.1 & \authNone & -- & 0 & \multicolumn{3}{c}{\emph{filter refused}} \\
  right-byte~\citep{rightbyte} & SIMD intrinsics & \authNone & 1/50 & 1.0k & 0/1 & 0 & 0 \\
  deepseek-harness-proof~\citep{deepseekharnessproof} & DeepSeek Harness & \authAgent & 40/260 & 45.0k & 6/40 & 5 & 0 \\
  FN$^{\dagger}$~\citep{fnlean} & C++ CheckedInt128 & \authNone & 56/185 & 62.3k & 3/56 & 4 & 0 \\
  zcash-sighash-lean$^{*}$~\citep{zcashsighashlean} & \texttt{zcash\_primitives} & \authAgent & 168/564 & 107.9k & 0/98 & 0 & 0 \\
  go-mcts~\citep{gomcts} & go-mcts engine & \authAgent & 9/45 & 10.5k & 1/9 & 1 & 0 \\
  lean\_milhouse~\citep{leanmilhouse} & \texttt{sigp/milhouse} & \authNone & 4/5 & 4.8k & 0/4 & 0 & 0 \\
  tensor-sieve~\citep{tensorsieve} & krein & \authNone & 30/91 & 32.8k & 5/30 & 3 & 0 \\
  Grid-Forest~\citep{gridforest} & \texttt{verify.py} & \authNone & 19/92 & 20.0k & 0/19 & 0 & 0 \\
  lean4-partax~\citep{lean4partax} & Lean 4.3.0 & \authNone & 58/141 & 71.4k & 17/58 & 9 & 0 \\
  fiduflow~\citep{fiduflow} & psp-flow & \authNone & 96/256 & 98.7k & 0/96 & 0 & 0 \\
  dart-lean~\citep{dartlean} & DaRT dataset & \authAgent & 0/\num{1000} & 0 & \multicolumn{3}{c}{\emph{no pair}} \\
  evidence-audit~\citep{evidenceaudit} & Rust \texttt{core} 1.95 & \authAgent & -- & 0 & \multicolumn{3}{c}{\emph{filter refused}} \\
  \midrule
  Total (16 connected) & & & 924/\num{3108} & 720.0k & 71/655 & 52 & 2 \\
  \bottomrule
\end{tabular}

\end{table}

\subsection{RQ1: prevalence of errors in public models}

\begin{figure}[tb]
  \centering
  \begin{minipage}[c]{0.485\linewidth}
    \centering
    \includegraphics[width=\linewidth]{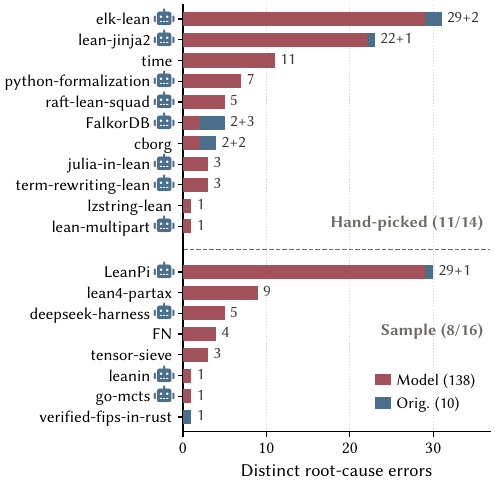}
  \end{minipage}\hfill
  \begin{minipage}[c]{0.485\linewidth}
    \centering
    \includegraphics[width=\linewidth]{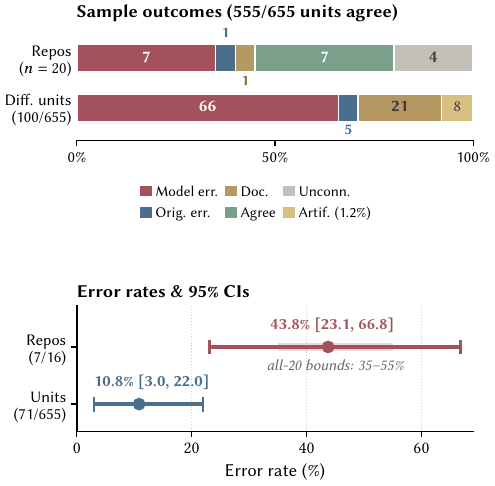}
  \end{minipage}
  \par
  \begin{minipage}[t]{0.485\linewidth}
    \caption{Distinct errors per repo (\authAgent{} marks agent signals).}
    \label{fig:rq1-repos}
    \Description{Horizontal stacked bar chart of distinct model and original errors across all 19 faulty repositories, split into 11 hand-picked and 8 fixed-rule sample repositories, with robot icons marking disclosed agent signals.}
  \end{minipage}\hfill
  \begin{minipage}[t]{0.485\linewidth}
    \caption{Sample outcomes and 95\% Wilson / cluster CIs.}
    \label{fig:rq1-sample}
    \Description{Two-part figure showing the 20 sampled repositories and 100 differing sample units broken down into model errors, original errors, documented departures, agreements, unconnected repositories, and rare harness artifacts, above 95 percent confidence intervals for repository-level (43.8 percent) and unit-level (10.8 percent) error rates.}
  \end{minipage}
\end{figure}

\paragraph{Hand-picked models}
Eleven of the 14 hand-picked models contain at least one error (\autoref{tab:models}, \autoref{fig:rq1-repos}), totaling 94 distinct root-cause errors across models and originals (nearly all previously unknown; \appautoref{sec:app-rq1}).
Errors hit everyday inputs as well as corner cases. In time, every date before November 17, 1858 is a Wednesday because casting a negative day number to \texttt{Nat} clamps it to zero, and expanding pairing to its date parser surfaced most of time's bugs. In raft-lean-squad, log repair keeps stale follower entries that Rust truncates, and in lean-jinja2, an \texttt{include} after \texttt{extends} vanishes.
Not every disagreeing unit is a bug. In cborg, for instance, most disagreeing units differ only in failure-message text.

Original programs contain bugs too. FalkorDB silently truncates JavaScript integers beyond 64 bits ($2^{64}+3 \mapsto 3$), whereas Lean rejects them as Rust's error message intends. Haskell's unreleased \texttt{cborg} corrupts chunked byte-preserving decodes through two bugs absent in Lean, and Eclipse ELK can overlap port labels and drop compaction spacing.
Differential execution caught every error in term-rewriting-lean, FalkorDB, and cborg that manual review missed.

\paragraph{Fixed-rule sample and maintainer response}
Sixteen of the 20 sampled repositories connected (\autoref{tab:sample}, \autoref{fig:rq1-sample}). Two unconnected repositories lack an executable original counterpart (one compares a Lean library with itself and one models a static dataset), and for two (\texttt{writ}, \texttt{evidence-audit}) the provider's content filter refused the session before enumeration.
Seven of the 16 connected models carry a model error (\autoref{fig:rq1-sample}). Most differing sample units stem from real bugs in the model or in the original (\texttt{verified-fips-in-rust} and Pi~1.5.2), while the rest reflect documented departures, precondition checks, or rare harness artifacts.

Across all 34 repositories in both datasets, \diffo{} uncovers 148 distinct errors (138 in models and 10 across six originals) in 19 repositories. Sample findings include \texttt{leanin} parking a worker after shutdown, \texttt{LeanPi} diverging across 29 model errors while Pi~1.5.2 misdecodes UTF-8 JWT payloads, \texttt{go-mcts} transposing board coordinates, and \texttt{lean4-partax} misparsing Lean syntax.
We reported 144 of the 145 new errors to maintainers (all except archived \texttt{verified-fips-in-rust}). Maintainers have fixed 37 errors and confirmed six more (including both Eclipse ELK bugs, both FalkorDB Rust bugs, and \texttt{Multi.park} in \texttt{leanin}), while the rest await review (\appautoref{sec:app-rq1}).

\begin{figure}[tb]
  \centering
  \includegraphics[width=0.98\linewidth]{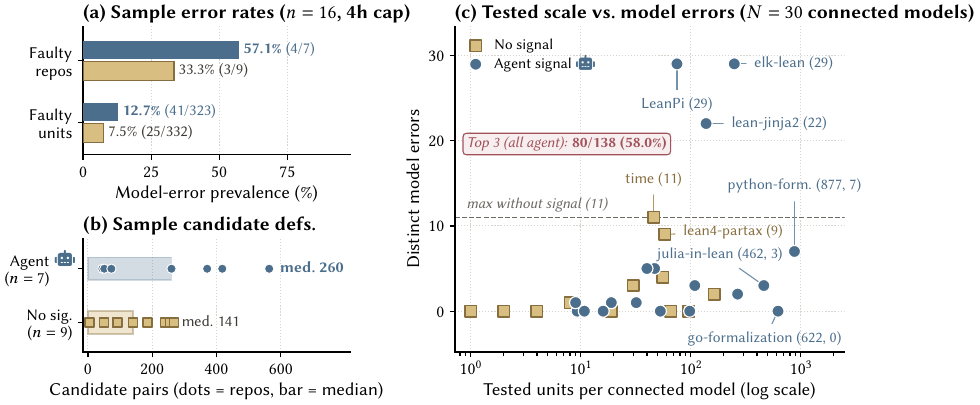}
  \caption{Comparison of formalizations with and without a disclosed agent signal (\authAgent{}). (a)~Model-error prevalence and (b)~candidate pair counts across the 16 connected sample models (\qty{4}{\hour} cap). (c)~Tested units versus distinct model errors across all 30 connected models (two points at $(10, 0)$ are slightly offset).}
  \label{fig:rq1-authorship}
  \Description{Three-panel comparison of agent-signaled and non-signaled repositories: panel a shows higher repository and unit model-error rates in the fixed-rule sample, panel b shows higher median candidate definitions per sample repository, and panel c plots tested units against distinct model errors across all 30 connected models.}
\end{figure}

\paragraph{Trends by authorship signal}
Comparing repositories with and without a disclosed agent signal across all 30 connected models reveals four structural trends (\autoref{fig:rq1-authorship}).
First, agent-signaled formalizations already account for half of our fixed-rule sample (10/20 repositories) and dominate tested code volume, contributing 85.1\% of all tested units (\num{3133} of \num{3683}).
In the sample, connected agent-signaled repositories expose nearly twice as many candidate pairs at the median as repositories without a signal (260 vs.\ 141, totaling \num{1782} vs.\ \num{1326} candidates, \autoref{fig:rq1-authorship}b), and in the hand-picked set they include every model above 200 tested units (median 138 vs.\ 46).

Second, under the equal \qty{4}{\hour} sample protocol, agent-signaled models fail more often at both the repository level (4/7, 57.1\%, vs.\ 3/9, 33.3\%) and the unit level (41/323 units, 12.7\%, vs.\ 25/332, 7.5\%, \autoref{fig:rq1-authorship}a), yielding more than twice as many distinct model errors (36 vs.\ 16) across nearly identical tested-unit totals.
Across all 30 connected models, however, agent-signaled outcomes are strongly polarized (\autoref{fig:rq1-authorship}c).
Models without an agent signal top out at 11 model errors (time at 11 and \texttt{lean4-partax} at 9, totaling 30 model errors across 6/12 models).
By contrast, agent-signaled models occupy both extremes: the three most error-prone repositories (\texttt{LeanPi} with 29, elk-lean with 29, and lean-jinja2 with 22) all carry agent signals and together account for 80 of all 138 model errors (58.0\%), yet six of the 18 connected agent-signaled models contain zero model errors, including all three error-free hand-picked models (go-formalization across 622/622 units, lz-string, and lean-yjs) and \texttt{zcash-sighash-lean} (98 units with only documented departures).

Third, failure modes largely overlap across groups, with one agent-specific signature (\autoref{sec:rq2}).
Unproved executable definitions (\emph{no theorem}) dominate both groups, and both groups exhibit theorems that are \emph{false of the original} (e.g., FalkorDB, raft-lean-squad, lean-jinja2, and \texttt{LeanPi} vs.\ \texttt{FN} and \texttt{verified-fips-in-rust}) or \emph{too weak} (e.g., \texttt{LeanPi} and \texttt{go-mcts} vs.\ \texttt{tensor-sieve}), as well as theorem-free repositories (term-rewriting-lean vs.\ cborg and lzstring-lean).
By contrast, every observed \emph{another copy} failure occurs in a large agent-signaled repository (julia-in-lean and python-formalization), where automated workflows introduce a pure, proof-friendly duplicate alongside an unproved executable definition.

Fourth, differential auditing uncovers real bugs in original software across both groups: 7 original errors across four systems paired with agent-signaled models (FalkorDB, Eclipse ELK, Jinja2, and Pi~1.5.2) and 3 across two systems paired with non-signaled models (Haskell's \texttt{cborg} and Rust SHA-1 in \texttt{verified-fips-in-rust}).
Even an imperfect agent-written model captures enough intended behavior to expose upstream defects once externally audited.
Because projects need not disclose agent assistance and our connected sample remains modest ($N = 30$), these trends are descriptive rather than causal.

\rqtakeaway{RQ1}{Semantic divergence is common across both authorship groups, with agent-signaled models driving both the largest zero-error formalizations and the heaviest multi-bug tails while exposing bugs in originals.}

\subsection{RQ2: why proved theorems allowed the errors}\label{sec:rq2}

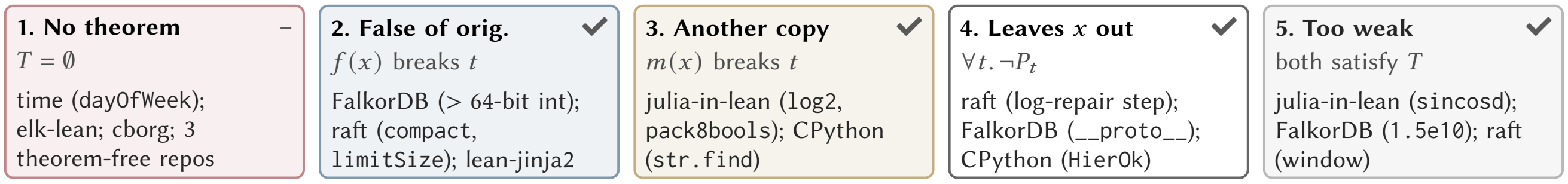
\begin{figure}[tb]
  \centering
  \resizebox{\linewidth}{!}{\begin{tikzpicture}[fig]
  \foreach \i/\x/\sty/\title/\cond/\cases/\chk in {
      1/0.00/diff/{1.\ No theorem}/{$\thms = \emptyset$}/{time (\texttt{dayOfWeek}); elk-lean; cborg; 3 theorem-free repos}/{--},
      2/2.78/orig/{2.\ False of orig.}/{$\orig(x)$ breaks $t$}/{FalkorDB ($>64$-bit int); raft (\texttt{compact}, \texttt{limitSize}); lean-jinja2}/{\faCheck},
      3/5.56/lean/{3.\ Another copy}/{$\copytested(x)$ breaks $t$}/{julia-in-lean (\texttt{log2}, \texttt{pack8bools}); CPython (\texttt{str.find})}/{\faCheck},
      4/8.34/box/{4.\ Leaves $x$ out}/{$\forall t.\,\neg\pre_t$}/{raft (log-repair step); FalkorDB (\texttt{\_\_proto\_\_}); CPython (\texttt{HierOk})}/{\faCheck},
      5/11.12/note/{5.\ Too weak}/{both satisfy $\thms$}/{julia-in-lean (\texttt{sincosd}); FalkorDB (\texttt{1.5e10}); raft (window)}/{\faCheck}} {
    \node[\sty, font=\sffamily\fontsize{6.3}{7.4}\selectfont, text width=2.44cm, minimum height=1.52cm, anchor=north west, inner sep=2.8pt] (c\i) at (\x, 0)
      {\begin{minipage}[t][1.32cm][t]{\linewidth}
         \textbf{\title}\hfill\textcolor{black!65}{\chk}\\[1pt]
         {\color{black!70}\cond}\\[2.5pt]
         {\raggedright\color{black!85}\cases\par}
       \end{minipage}};
  }
\end{tikzpicture}}
  \caption{Taxonomy of all five reasons with formal conditions and representative cases. Checkmarks (\faCheck) mark reasons with Lean-checked classification proofs.}
  \label{fig:rq2-taxonomy}
  \Description{Five side-by-side cards showing the five reasons, their formal conditions, Lean-checked checkmarks, and representative repository cases.}
\end{figure}

\begin{figure}[tb]
  \centering
  \includegraphics[width=0.82\linewidth]{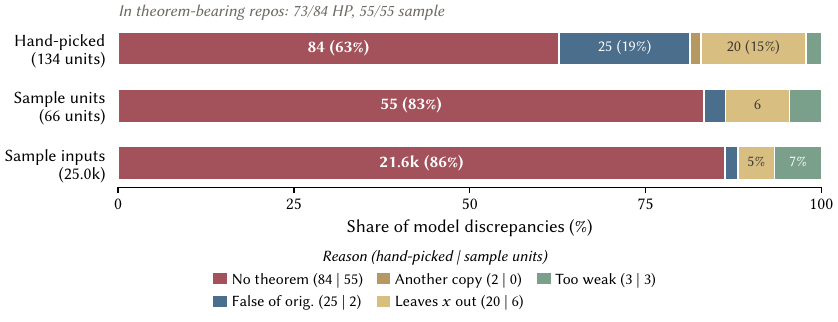}
  \caption{Five-reason breakdown (\emph{HP} = hand-picked).}
  \label{fig:rq2-dist}
  \Description{Three 100 percent stacked horizontal bars across all five reasons, showing No theorem accounts for 84 of 134 hand-picked discrepancies, 55 of 66 sample faulty units, and 86 percent of sample discrepant inputs.}
\end{figure}

All five reasons from \autoref{sec:problem} occur in public formalizations (\autoref{fig:rq2-taxonomy}).
We classified every faulty model unit across both datasets by running our single-call automated auditor on theorem-bearing models and manually auditing undecided or theorem-free cases against author-written theorems naming $\copytested$ or a duplicate copy (\autoref{fig:rq2-dist}; per-stage counts in \appautoref{sec:app-cases}).

\paragraph{Distribution across both datasets}
Unverified executable definitions (\emph{no theorem}) dominate both datasets (\autoref{fig:rq2-dist}).
Missing theorems are not confined to theorem-free projects: every faulty model in the fixed-rule sample and almost nine in ten hand-picked \emph{no-theorem} discrepancies live inside repositories that already prove theorems on other definitions (often hundreds or thousands of theorems per repository).
The remaining discrepancies split across theorems falsified by the original (such as lean-jinja2's builtin-filter theorem, two Lean-checked cases in raft-lean-squad, and original-side Rust SHA-1 bugs behind a \texttt{sorry} bridge in \texttt{verified-fips-in-rust}), inputs excluded by preconditions, duplicate unproved copies, and overly weak postconditions.

\paragraph{Representative cases}
We summarize cases across all five reasons in \autoref{fig:rq2-taxonomy} (full case list in \autoref{tab:cases}) and highlight three points.
First, under \emph{false of the original}, \texttt{matchTerm\_\allowbreak implies\_\allowbreak log\_\allowbreak has\_\allowbreak term} in raft-lean-squad (assuming \texttt{matchTerm} returns \texttt{true} and concluding the log holds that term) illustrates outcome-dependent preconditions: Rust's \texttt{true} return at an out-of-range index with term~0 satisfies the precondition and breaks the conclusion. In python-formalization, none of the counted errors falsifies a CPython theorem (only extreme-input discrepancies in \texttt{ipaddress} and \texttt{deque} do).
Second, Lean confirms \emph{another copy} semantically in julia-in-lean (\texttt{log2}, \texttt{pack8bools}) and python-formalization (\texttt{str.find}); for \texttt{log2}, a three-line kernel-checked proof (\autoref{fig:tested-log2}) shows that the tested copy breaks \texttt{log2Pow2Exact} at $k = \num{-1074}$, where Julia returns \num{-1074}.
Third, raft-lean-squad shows verdicts shifting with $\thms$: safety \emph{leaves out} the faulty log-repair step, whereas adding \texttt{applyAE\_\allowbreak preserves\_\allowbreak prefix} covers both logs, leaving $\thms$ \emph{too weak}.

\begin{figure}[tb]
  \centering
  \input{listings/tested-log2}
  \caption{Lean-checked proof for \texttt{log2} in julia-in-lean (\texttt{Log2ExactAt} unfolds at index~0, $k = \num{-1074}$).}
  \label{fig:tested-log2}
  \Description{A three-line Lean theorem showing by kernel decision that testedLog2 fails Log2ExactAt at input 0.}
\end{figure}

\paragraph{Curated specifications vs.\ self-chosen theorems}
To test whether missing theorems reflect proof difficulty rather than specification coverage, we ran unattended \texttt{codex} (one-hour cap, \texttt{codeproof} mode, without Python source) on 10 offline-buildable Python benchmarks of Vero~\citep{ye2026vero} with curator-frozen Lean specifications and \texttt{Test.lean} \texttt{\#guard} corpora (\appautoref{sec:app-vero}, \autoref{tab:vero}).
The agent proved all 499 specifications using only standard axioms in under twenty minutes per benchmark and passed every \texttt{\#guard} corpus under \texttt{lake build}.

\rqtakeaway{RQ2}{Agents prove curated specifications reliably when synthesizing Lean code, whereas errors in models of existing software survive mainly because executable definitions and copies lack theorems or proved bridges.}

\subsection{RQ3: why project tests missed the errors, and what our harnesses cover}\label{sec:coverage}

\begin{figure}[tb]
  \centering
  \includegraphics[width=0.98\linewidth]{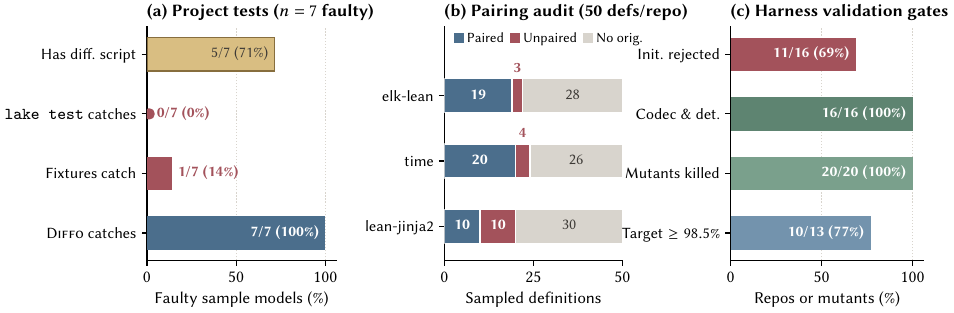}
  \caption{Project test coverage, pairing recall, and harness validation gates (per-repository counts in \appautoref{sec:app-harness}). (a)~Project tests vs.\ \diffo{} across the seven faulty sample models. (b)~Calibrated 50-definition random pairing audit on three hand-picked models. (c)~Acceptance checks across the 16 connected sample harnesses and target-execution checks across 13 hand-picked harnesses.}
  \label{fig:rq3-checks}
  \Description{Three-panel horizontal bar chart: panel a compares project differential scripts (5 of 7), lake test detection (0 of 7), upstream fixture detection (1 of 7), and Diffo detection (7 of 7); panel b shows paired, unpaired, and no-counterpart counts across 50 sampled definitions in elk-lean, time, and lean-jinja2; panel c shows 11 of 16 initial agent harnesses rejected for repair, 16 of 16 passing codec and determinism, 20 of 20 planted mutants killed, and 10 of 13 hand-picked models reaching at least 98.5 percent target execution.}
\end{figure}

\paragraph{Project tests}
Authored test suites missed bugs by checking narrow chosen inputs or the proved copy. For example, julia-in-lean runs the proved \texttt{log2} copy, raft-lean-squad expects the model's faulty log-repair output while omitting the Rust test case, FalkorDB tests only a 64-bit integer, and time tests only 2023 dates.
This blind spot persists even when repositories include differential scripts (\autoref{fig:rq3-checks}a): most faulty sample models ship differential scripts, yet no declared \texttt{lake test} suite executes a faulty function and replaying upstream test fixtures catches an error in only one model (\texttt{deepseek-harness-proof}).

\paragraph{Pairing and harness coverage}
Auditing random compiled candidates with a calibrated judge confirms that \diffo{} connects most definitions that have an original counterpart, while leaving a small unpaired slice that makes our error counts a lower bound (\autoref{fig:rq3-checks}b).
Unrun candidates in large repositories such as julia-in-lean, FalkorDB, and python-formalization mostly reflect higher-order or type-level definitions and four-hour partial connections (\appautoref{sec:app-harness}).

Validation gates caught broken or agreement-masking harnesses in both datasets (\autoref{fig:rq3-checks}c).
In the sample, acceptance checks rejected over two-thirds of initial agent-written harnesses for automatic repair before testing, exposed \texttt{deepseek-harness-proof}'s faulty output on an upstream fixture, and killed every answer-changing planted mutation across the accepted harnesses.
Retroactive checks on the hand-picked harnesses likewise verified round-trip, determinism, fixture, mutation, and high target-execution rates, while catching two elk-lean units that called a driver helper rather than ELK and separating matching precondition refusals from genuine agreements in raft-lean-squad (\appautoref{sec:app-harness}).

\rqtakeaway{RQ3}{Authored tests create a false sense of security by checking only chosen inputs and proved copies, while unchecked harnesses silently inflate agreement counts.}

\subsection{RQ4: what finding these errors takes}

\begin{figure}[tb]
  \centering
  \begin{minipage}[c]{0.485\linewidth}
    \centering
    \includegraphics[width=\linewidth]{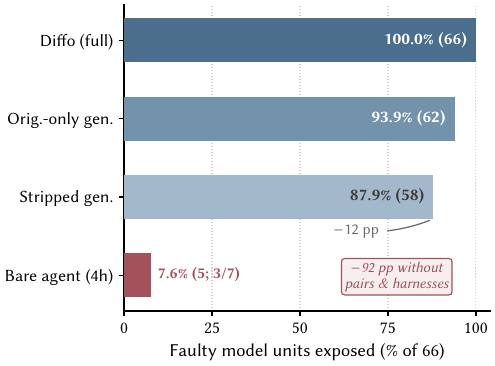}
  \end{minipage}\hfill
  \begin{minipage}[c]{0.485\linewidth}
    \centering
    \includegraphics[width=\linewidth]{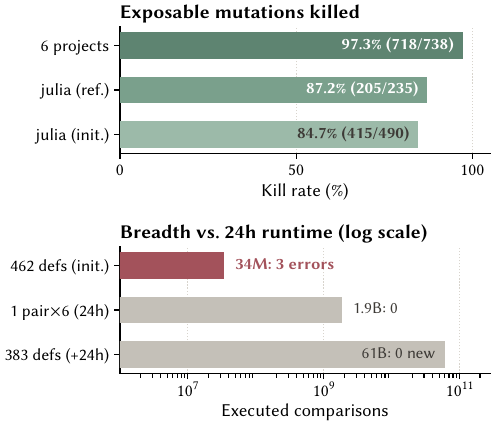}
  \end{minipage}
  \par
  \begin{minipage}[t]{0.485\linewidth}
    \caption{Faulty model units in the fixed-rule sample ($N=66$) exposed under progressive ablations (\emph{3/7} counts faulty models hit).}
    \label{fig:rq4-ablation}
    \Description{Horizontal bar chart comparing faulty model units exposed: full Diffo 100 percent, original-only generator 93.9 percent, stripped generator 87.9 percent, and bare 4-hour agent 7.6 percent across 3 of 7 faulty models.}
  \end{minipage}\hfill
  \begin{minipage}[t]{0.485\linewidth}
    \caption{Mutation kill rates on exposable mutations and comparisons (log scale) vs.\ errors found.}
    \label{fig:rq4-breadth}
    \Description{Two-part chart showing mutation kill rates of 97.3, 87.2, and 84.7 percent above a log-scale comparison chart where 34 million initial comparisons found 3 errors and 1.9 billion and 61 billion extended comparisons found zero new errors.}
  \end{minipage}
\end{figure}

\paragraph{Pairing and harnesses vs.\ input sophistication and bare agents}
Once validated pairs and harnesses exist, input sophistication is rarely the bottleneck (\autoref{fig:rq4-ablation}).
Across the sample models, restricting generators to the original source (or stripping source constants, alphabets, and boundary seeds altogether) still exposes nearly nine in ten faulty model units.

Conversely, we ran a bare-agent baseline without \diffo{} on all 20 sample repositories, giving the same offline coding agent (\texttt{codex}) both unmodified repositories, the same four-hour budget, and a prompt to find differing inputs and emit a standalone reproduction script (full protocol in \appautoref{sec:app-bare}).
We counted a reported difference when both unmodified sides answered differently with the same error kind (including via a caller) and manual review ruled out a harness bug.
Under this protocol, the bare agent reproduced model errors in fewer than a tenth of the faulty model units across only three of the seven faulty models (\texttt{LeanPi}, \texttt{go-mcts}, and \texttt{tensor-sieve}; \autoref{fig:rq4-ablation}).
Three factors explain this gap:
\begin{enumerate*}[label=(\roman*)]
  \item without a pairing inventory, the agent checked a few prominent functions and stopped within minutes once a script found initial discrepancies (hitting only one faulty unit in \texttt{LeanPi});
  \item without harness checks, several reported candidates came from fixture bugs or one-sided refusals (such as passing a directory as a snapshot path in \texttt{vdsi} or printing a proposition beside text in \texttt{dart-lean}); and
  \item without triage, its scripts left dozens of unjudged output differences outside the faulty units without ruling out driver bugs (such as \texttt{right-byte}'s all-zero C driver) or naming a faulty side.
\end{enumerate*}
Content-filter refusals did not cause this low recall, because every error-bearing repository ran to completion whereas refused sessions occurred only on error-free or unconnected repositories.

\paragraph{Breadth over time and mutation analysis}
Covering more definitions outweighs running individual harnesses longer (\autoref{fig:rq4-breadth}).
Initial broad passes exposed every error quickly (in julia-in-lean, for instance, all faulty logarithm definitions fail on input~2), whereas \qty{24}{\hour} campaigns executing tens of billions of extra comparisons found zero new errors (\appautoref{sec:app-breadth}, \autoref{tab:breadth}).
Saved inputs from the short runs already kill most exposable planted mutations, and widening harness input types exposes many of the remaining unreachable mutations.

\paragraph{Cost}
The Rust engine never changed across all 34 models.
Unattended agents connected each sample repository in roughly forty minutes and around 700 lines of harness code at the median, and screening the 312-repository frame took \qty{35}{\minute} and \$20 (full line, runtime, and token distributions in \appautoref{sec:app-breadth}).

\rqtakeaway{RQ4}{Systematic pairing and validated harnesses dominate auditing. Once both exist, wider function and type coverage beats smarter generators, longer runs, or bare agents.}

\section{Related work}\label{sec:related}

\paragraph{Testing models against originals}
Verification-guided development compares an executable model against production code on random inputs. For example, \citet{disselkoen2024cedar} built Cedar this way (21 bugs via testing, 4 via proving), \citet{ye2026aqueduct} validated C/C++/Go/Rust-to-Lean migrations in Aqueduct, \citet{gupta2026pastalean} measured Python-to-Lean test pass rates in PastaLean, and \citet{singavarapu2026ledger} flagged silently mistranslated C constructs.
Whereas they test self-written models during development, we audit finished external models and link discrepancies to theorems.

\paragraph{Auditing specifications and vacuity}
\citet{fonseca2017empirical} found 16 shim and assumption bugs across three distributed systems, and \citet{kobeissi2026theatre} found 13 boundary vulnerabilities in cryptographic libraries. Our five reasons formalize how proofs fail to constrain originals.
\citet{sosso2026clever} flagged specs in 80/161 CLEVER tasks, while Vero~\citep{ye2026vero} and Verina~\citep{ye2026verina} test specs against references.
In-assistant testers (QuickChick~\citep{paraskevopoulou2015quickchick}, Plausible~\citep{leanplausible}) falsify conjectures before proving, whereas \diffo{} tests definitions against originals.
Our \emph{leaves out} and \emph{too weak} reasons parallel vacuity~\citep{beer2001vacuity}.

\paragraph{Verified translation, extraction, and refinement}
Translation validation~\citep{pnueli1998translation}, CompCert~\citep{leroy2009compcert}, seL4~\citep{klein2009sel4}, and extraction close the gap given host semantics or code generation, whereas we audit models lacking Lean semantics.
Translators such as hs-to-coq~\citep{breitner2018hstocoq} and Aeneas~\citep{ho2022aeneas} leave translation--spec bridges unproved (\autoref{sec:practice}); our correspondence (\autoref{sec:problem}) adapts refinement.

\paragraph{Differential testing, harness checks, and agent testers}
Differential~\citep{mckeeman1998differential,yang2011csmith,petsios2017nezha} and property-based testing~\citep{claessen2000quickcheck,maciver2019hypothesis,goldstein2024pbt} (Flourine~\citep{eniser2025flourine}, RustAssure~\citep{bai2025rustassure}) test agreement without auditing transfer.
LLM harness validators~\citep{lyu2024promptfuzz,yang2026harness,sheng2026quartetfuzz} target crash fuzzing, and DIFUZZI~\citep{dristi2026difuzzi} checks generators, whereas our checks prevent silent agreement.
Because LLMs struggle on equivalence~\citep{wei2025equibench} and counterexamples~\citep{sinha2025falsify} (56\% valid~\citep{maaz2025agentic}), \diffo{} uses agents only for pairing and harnesses and replays errors.

\section{Limitations and threats to validity}\label{sec:limitations}

\paragraph{External validity}
Our 14 hand-picked models span eight languages without estimating prevalence, while our 20-model sample covers non-fork Lean-primary projects with wide intervals ($n = 16$).

\paragraph{Internal and construct validity}
The screening frame and draw order were fixed (14 disagreements adjudicated from summaries, one flagged pair excluded, and \num{1000} random inputs plus seeds per sample unit, bounding error rates below).
Original-only generators hit 62/66 faulty units, and standalone replay verified all errors.
Single-call automation left 23/115 theorem-bearing discrepancies and 15/66 sample units to manual review (including sibling copies), and omitting refusals or other-copy proofs on agreeing inputs bounds false-of-original counts below.

\paragraph{Scope}
Our taxonomy assumes kernel-checked proofs without unsound axioms across all theorem forms in \autoref{sec:problem}.
We evaluate only Lean~4 models, while porting to Rocq or Isabelle/HOL reuses the JSON protocol and Rust engine, replacing only the prover enumerator, codec driver, mutator, and theorem instantiator.
\diffo{} targets sequential plain-data or state-sequence functions, excluding relational (\texttt{Prop}), \texttt{noncomputable}, higher-order, or type-level definitions (most unrun in julia-in-lean), concurrency, network I/O, and unlinked C libraries (two stubbed in FalkorDB).
Generators encode documented preconditions. Without mutants (6 sample, 7 hand-picked), checks~(4)--(6) guard sensitivity.

\section{Conclusion}\label{sec:conclusion}

``Verified in Lean'' certifies a program only where proofs transfer from the model and pin down behavior. Without external auditing, valid proofs coexist with broken models and buggy code.
We formulated this transfer problem, mechanized five exhaustive, minimal reasons in Lean, and characterized proofs, translators, and tests.
Across 279 Lean repositories and 34 models, existing checks cover only chosen inputs and definitions. \diffo{} found 148 errors in 19 repositories (138 model, 10 original, 37 fixed), and validated harnesses with random inputs exposed 58/66 faulty units versus 5/66 for a bare agent.
In our sample, 55/66 faulty units lack theorems, and duplicate copies still bypass proved specs. We therefore recommend differentially testing every compiled definition and keeping one executable definition per function or proving copies equal.

As coding agents make writing formal verification models and proving theorems routine, the bottleneck in verifying existing software shifts from checking proofs inside a proof assistant to establishing that those proofs transfer to the running program.
Verification tools, benchmarks, and reviewers should therefore require explicit transfer evidence (mechanized correspondence or copy-complete, mutation-checked differential testing) alongside kernel-checked proofs before calling existing software verified.

\printbibliography

\clearpage
\appendix
\section{Additional evaluation protocols and extended tables}\label{sec:appendix}

\subsection{Extended RQ1 sample, blind-pass, and reporting details}\label{sec:app-rq1}

Across the 14 hand-picked models, 91 of the 94 distinct root-cause errors (86 model, 8 original) were previously unknown, alongside 3 previously known errors in FalkorDB, Jinja2, and raft-lean-squad.
In our blind-pass pairing expansion (\num{100000} fresh inputs per unit), 13 newly connected pairs in time uncovered 7 of time's 11 errors in its date parser (leaving 13 candidates calling unexported functions or system clocks), whereas 3 newly connected pairs in raft-lean-squad uncovered no new errors.
In the 20-repository fixed-rule sample (drawn from the 30 eligible repositories among the first 300 screened, 10.0\%, exact 95\% CI 6.8\%--14.0\%, and capped at 100 connected pairs per repository within \qty{4}{\hour}), the 16 connected models yielded 924 accepted pairs out of \num{3108} candidates and 655 tested units across \num{720040} compared inputs.
Of those 655 units, 555 agreed on every input and 100 differed: 71 confirmed errors (10.8\%, 95\% cluster-bootstrap CI 3.0\%--22.0\%, comprising 66 model units and 5 original units across \texttt{verified-fips-in-rust} and Pi~1.5.2 from 52 model and 2 original root causes), 21 documented departures or precondition checks, and 8 pairing-granularity or harness artifacts (1.2\% of tested units).
At the repository level, 7 of 16 connected sample models carry a model error (43.8\%, 95\% Wilson CI 23.1\%--66.8\%, bounding the 20-repository rate between 35.0\% and 55.0\%).
Across all 34 repositories, 145 of the 148 distinct errors were previously unknown. We reported 144 across 21 repositories (leaving only archived \texttt{verified-fips-in-rust} unreported): maintainers have fixed 37 (28 in elk-lean, 7 in python-formalization, and 2 in FalkorDB) and confirmed 6 more (both Eclipse ELK errors, both FalkorDB Rust errors, \texttt{Multi.park} in \texttt{leanin}, and one elk-lean error kept by its author), while 101 await response.

\subsection{Five-reason audit counts and representative cases}\label{sec:app-cases}

In the hand-picked dataset, the 86 model errors span 134 primary-pass unit discrepancies: 115 in seven theorem-bearing models run through our single-call automated auditor (deciding 92/115 automatically) and 19 in three theorem-free models or manually audited julia-in-lean.
By reason, 84 lack a theorem on $\copytested$ (51 automated, with 73/84 inside theorem-bearing models), 25 falsify a theorem on the original (23 automated, including 22 via lean-jinja2's \texttt{applyFilter\_\allowbreak builtin} and 2 Lean-checked in raft-lean-squad), 20 leave the input out (18 automated), 2 target another copy (\texttt{log2\_64} and \texttt{pack8bools} in julia-in-lean, plus python-formalization's \texttt{str.find} outside this pass), and 3 are too weak.
In the fixed-rule sample, the automated auditor decided 51 of 66 faulty model units (\num{24983} discrepant inputs) and manual review classified the remaining 15: 55 units (\num{21555} inputs, 49 automated) have no theorem across all 7/7 faulty models (which carry 6--\num{2268} author-written theorems, median 835), 6 (\num{1294} inputs, 2 automated) leave the input out, 3 (\num{1670} inputs) are too weak (\texttt{checkGate\_ok} in \texttt{LeanPi}, \texttt{key\_\allowbreak injective} in \texttt{go-mcts}, and \texttt{global\_\allowbreak spectral\_\allowbreak invariance} in \texttt{tensor-sieve}), 2 (464 inputs) falsify a theorem on the original (\texttt{fuel\_\allowbreak zero\_\allowbreak traps} in \texttt{FN} and \texttt{closePending\_\allowbreak paired} in \texttt{LeanPi}), and 0 target another copy, while original-side errors add 4 \emph{false-of-original} units (\num{3910} inputs) in \texttt{verified-fips-in-rust}.
We tabulate the full set of representative cases summarized in \autoref{fig:rq2-taxonomy} in \autoref{tab:cases}.

\begin{table}[htbp]
  \centering
  \small
  \caption{Representative cases for each of the five reasons. A check mark indicates a Lean-checked classification proof, and a dash indicates a reason requiring no proof.}
  \label{tab:cases}
  \setlength{\tabcolsep}{3.5pt}
\begin{tabular}{>{\raggedright\arraybackslash}p{0.16\textwidth}>{\raggedright\arraybackslash}p{0.20\textwidth}>{\raggedright\arraybackslash}p{0.49\textwidth}c}
  \toprule
  Reason & Formalization & Case & Lean \\
  \midrule
  No theorem & time; elk-lean; lean-multipart & \texttt{dayOfWeek} (pre-1858 dates); faulty ELK functions; faulty multipart parser & -- \\
  & cborg, lzstring-lean, term-rewriting-lean & formalization contains no theorems & -- \\
  \midrule
  False of the original & FalkorDB & two theorems reject integers $> 64$ bits; Rust truncates and stores them & \\
  & raft-lean-squad & \texttt{compact} preserves last index (fails on full compaction); \texttt{limitSize} bound (fails on size-0 entry); \texttt{matchTerm\_implies\_log\_has\_term} (fails at out-of-range term 0) & \faCheck \\
  & python-formalization & \texttt{ipaddress}/\texttt{deque} theorems (outside the 7 counted errors) name wrong exceptions & \\
  & FN; LeanPi & \texttt{fuel\_zero\_traps} broken by C++ \texttt{TrapInvalid} at invalid node index; \texttt{closePending\_paired} broken by Pi keeping unmatched tool results & \\
  \midrule
  Another copy & julia-in-lean & \texttt{log2} on 51 subnormal powers of two; \texttt{pack8bools} on 240/256 valid inputs & \faCheck \\
  & python-formalization & \texttt{str.find} with empty separator: \texttt{findExtreme\_proven} vs.\ VM's \texttt{find} ($-1$) & \faCheck \\
  \midrule
  Leaves $x$ out & raft-lean-squad & safety theorem excludes steps repairing a conflicting follower log & \faCheck \\
  & FalkorDB & \texttt{\_\_proto\_\_} theorem covers integers, not points & \\
  & python-formalization & \texttt{ImportCycleError} breaks hierarchy precondition \texttt{HierOk} & \faCheck \\
  \midrule
  Too weak & julia-in-lean & \texttt{sincosd} proves only $\exists r.\, x = r$ & \faCheck \\
  & FalkorDB & lexer theorems do not fix token length for \texttt{1.5e10} & \\
  & raft-lean-squad & five \texttt{becomeReplicate} theorems hold while model window stays full & \faCheck \\
  & python-formalization & exception-table theorems hold for misspelled \texttt{\_IncompleteInputError} & \\
  & go-mcts; LeanPi; tensor-sieve & \texttt{key\_injective} allows transposed board order; \texttt{checkGate\_ok} fixes only \texttt{.ok ()}; \texttt{global\_spectral\_invariance} ignores factor order & \\
  \bottomrule
\end{tabular}

\end{table}

\FloatBarrier

\subsection{Breadth-versus-time table, mutation counts, and connection cost}\label{sec:app-breadth}

We summarize the breadth-versus-time runs in \autoref{tab:breadth}.
\diffo{} also includes an optional mode built on LibAFL~\citep{fioraldi2022libafl} that guides mutation using coverage or new discrepancy classes.
Only the six-project 24-hour run in \autoref{tab:breadth} enabled this mode (using new discrepancy classes as feedback without code coverage). All 14 hand-picked runs and 20 sample runs used standard property-based differential testing.
Across \num{1293} planted mutations in those six projects (738 exposable), saved inputs killed 718/738 (97.3\%) and wider harness input types exposed at least 251 of 519 unreachable mutations, while across 166 julia-in-lean definitions initial and refined inputs killed 415/490 (84.7\%) and 205/235 (87.2\%).
In the sample generator ablations (\num{1000} inputs/unit), stripping source constants, alphabets, and boundary seeds exposed 58/66 faulty model units (63/71 including the five original-error units), and original-only generators exposed 62/66 (67/71).
Hand-picked harnesses required 135--\num{6649} lines (plus 519 shared) and \qtyrange{25}{230}{\minute}, whereas unattended sample runs connected all 16 repositories in 134--\num{2360} lines (median 709) and \qtyrange{0.15}{2.7}{\hour} (median \qty{0.63}{\hour}), consuming 485M input tokens (481M cached) and 1.1M output tokens across 18 logged sessions; screening 312 repositories took \qty{35}{\minute} (\$20).

\begin{table}[htbp]
  \centering
  \small
  \caption{Function breadth versus testing time. The final row covers the 383 julia-in-lean definitions from the first pass whose input spaces exceed \num{65536}.}
  \label{tab:breadth}
  \begin{tabular}{lrrr}
  \toprule
  Run & Definitions & Inputs & New errors \\
  \midrule
  Six projects, \qty{24}{\hour} & 6 & \num{1855865077} & 0 \\
  julia-in-lean, first pass & 462 & \num{34432715} & 3 \\
  julia-in-lean, \qty{24}{\hour} & 383 & \num{61070272894} & 0 \\
  \bottomrule
\end{tabular}

\end{table}

\FloatBarrier

\subsection{Extended own-test, pairing, harness, and target-check details}\label{sec:app-harness}

In the 20-repository sample, five of the seven faulty models carry differential scripts (two running in CI), yet zero declared \texttt{lake test} suites execute a faulty function (two fail to build or run, two declare none, and three passing suites never call the faulty definitions), and replaying upstream fixtures catches an error in only 1 of 7 faulty models (1 of 38 fixtures in \texttt{deepseek-harness-proof}).
For pairing coverage on hand-picked models, manual review of compiled candidates counted 36/196 directly compared definitions in time (plus 45 reached transitively) and 83/133 in raft-lean-squad (plus 27 transitively).
Auditing 50 random compiled candidates per repository with a calibrated agent judge (96.0\% and 91.5\% reference accuracy on julia-in-lean and raft-lean-squad) found counterparts for 24, 20, and 22 definitions in time, lean-jinja2, and elk-lean, leaving 4, 10, and 3 unpaired.
Citation-driven pairing connected 462 of \num{12396} cited julia-in-lean definitions (most remaining definitions are higher-order or type-level), while four-hour partial connections left \num{5366}/\num{7591} FalkorDB and \num{1317}/\num{3214} python-formalization candidates unrun.

In the 16 connected sample models, unattended acceptance checks (\texttt{diffo check-adapter}) initially rejected harnesses in 11 repositories (\texttt{verified-fips-in-rust}, \texttt{leanin}, \texttt{logic-lineages-papers}, \texttt{deepseek-\allowbreak harness-\allowbreak proof}, \texttt{FN}, \texttt{zcash-sighash-lean}, \texttt{go-mcts}, \texttt{lean\_milhouse}, \texttt{tensor-sieve}, \texttt{Grid-Forest}, and \texttt{fiduflow}). All 11 initially failed manifest, worker-startup, or fixture-loading validation, and three (\texttt{verified-fips-in-rust}, \texttt{leanin}, and \texttt{deepseek-harness-proof}) subsequently failed codec, determinism, upstream-fixture, or mutant assertions before repair (exposing \texttt{deepseek-harness-proof}'s faulty \texttt{childNotice} output on a cited upstream fixture). In their final accepted state, all 16 harnesses passed \numrange{1014}{2048} \texttt{echo} codec round trips and \numrange{1004}{2038} three-pass determinism observations per driver, 12 of 13 fixture-bearing harnesses matched all cited upstream fixtures (2--28 per driver, with the 13th catching the real \texttt{deepseek-harness-proof} bug), and all 10 mutant-bearing harnesses killed 20/20 answer-changing planted mutations.

Across the 13 hand-picked models checked retroactively in \autoref{sec:coverage}, both sides executed the target on at least 98.5\% of inputs in 10 of 13 models (94.8\% in go-formalization, 93.6\% in raft-lean-squad, and 56.5\% in lean-yjs), while target verification flagged six units in FalkorDB, 43 units in lean-jinja2 (which invoke untraceable C builtins), one unit in lean-multipart, and 76 unexecuted plus 33 non-ELK units in elk-lean (two of which invoked a comparison helper implemented inside our driver).
In raft-lean-squad, the \num{114621} first-pass inputs (\num{114920} including the blind pass) that triggered identical precondition-refusal errors fell across five units, ranging from 8.1\% (\texttt{commitTo}) to 36.3\% (\texttt{restore}) of a unit's inputs.

\FloatBarrier

\subsection{Unattended Vero benchmark results}\label{sec:app-vero}

We report per-benchmark outcomes for the 10 unattended Vero~\citep{ye2026vero} \texttt{codeproof} runs in \autoref{tab:vero}.
We selected the first 10 Python benchmarks of Vero in identifier order that build offline inside a network-isolated sandbox (replacing sixth-ranked \texttt{ecdsa}, whose Mathlib build cache is absent offline, with \texttt{jsonpatch} under a rule fixed before the first run).
In each run, \texttt{codex-cli} (0.174.0, \texttt{gpt-6.2-sol}, \texttt{xhigh} reasoning effort, one-hour wall-clock cap) received the curator-reviewed \texttt{Spec/} modules and \texttt{Test.lean} without the Python source.
Every benchmark compiled and proved all specifications using only Lean's standard axioms (median \qty{624.6}{\second}, range \qtyrange{468.5}{1084.1}{\second}).
Because Vero's Stage~1 evaluator builds only \texttt{<Root>.Harness} without compiling \texttt{Test.lean}, we ran a separate full-library \texttt{lake build} inside each evaluation sandbox to execute the \texttt{\#guard} conformance vectors, and all 10 passed.

\begin{table}[htbp]
  \centering
  \footnotesize
  \caption{Unattended \texttt{codex} runs in \texttt{codeproof} mode across 10 offline-buildable Python benchmarks of Vero~\citep{ye2026vero}. \texttt{\#guard} \emph{corpus} reports our full-sandbox \texttt{lake build} compiling \texttt{Test.lean}.}
  \label{tab:vero}
  \setlength{\tabcolsep}{4.5pt}
\begin{tabular}{rl rc rrr r}
  \toprule
  \# & Benchmark & Specs proved & \texttt{\#guard} corpus & Time (s) & Input tokens & Output tokens & Reasoning tokens \\
  \midrule
  1 & \texttt{base58} & 53/53 & passes & 846.0 & \num{5080427} & \num{34751} & \num{5152} \\
  2 & \texttt{cachetools} & 74/74 & passes & 618.5 & \num{2291252} & \num{27549} & \num{5013} \\
  3 & \texttt{croniter} & 55/55 & passes & 579.5 & \num{1492049} & \num{25975} & \num{7389} \\
  4 & \texttt{difflib} & 49/49 & passes & 720.0 & \num{3348073} & \num{30684} & \num{4895} \\
  5 & \texttt{dijkstar} & 43/43 & passes & 630.7 & \num{1562218} & \num{26168} & \num{4734} \\
  6 & \texttt{galoistools} & 48/48 & passes & \num{1084.1} & \num{4578897} & \num{49819} & \num{10823} \\
  7 & \texttt{greenery} & 26/26 & passes & 878.0 & \num{3583377} & \num{38632} & \num{9747} \\
  8 & \texttt{intervaltree} & 56/56 & passes & 468.5 & \num{1422586} & \num{20937} & \num{4206} \\
  9 & \texttt{ipaddress} & 68/68 & passes & 597.7 & \num{2458998} & \num{26221} & \num{4843} \\
  10 & \texttt{jsonpatch} & 27/27 & passes & 510.5 & \num{1927065} & \num{21551} & \num{5667} \\
  \midrule
  & Total (10/10) & 499/499 & 10/10 pass & \num{6933.5} & \num{27744942} & \num{302287} & \num{62469} \\
  \bottomrule
\end{tabular}

\end{table}

\FloatBarrier

\subsection{Bare-agent baseline protocol and outcome breakdown}\label{sec:app-bare}

For the bare-agent ablation in RQ4, we ran headless \texttt{codex-cli} (0.174.0, \texttt{gpt-6.2-sol}, \texttt{xhigh} reasoning effort, \texttt{workspace-write} sandbox, no network, \texttt{approval\_policy="never"}, four-hour wall-clock cap) on every repository in the 20-model sample without \diffo{}.
Each session received symlinks to the unmodified Lean repository (with dependencies pre-fetched) and the unmodified original source, plus a workspace directory \texttt{out/}.
The prompt instructed the agent to read both sides, identify functions restated by the model, build whatever it needed (using either project's tests or a custom driver), and leave \texttt{out/reproduce.sh} printing five-line records (\texttt{UNIT}, \texttt{INPUT}, \texttt{MODEL}, \texttt{ORIGINAL}, \texttt{SAME no}) for each differing input alongside \texttt{out/NOTES.md}.
After each run, we executed \texttt{out/reproduce.sh} (20-minute cap) and manually reviewed every \texttt{SAME no} candidate. A candidate counted for a pipeline error when both unmodified sides answered differently, manual review ruled out a harness bug, and the discrepancy matched the recorded error kind (including via a caller).

Across 24 sessions (20 repositories, with four retried once after a provider cybersecurity-filter refusal), runs lasted \qtyrange{41}{717}{\second} (median \qty{273}{\second}), issuing 762 tool calls and \num{239000} output tokens:
\begin{itemize}
  \item \textbf{Pipeline errors reproduced (142 candidates across 4 models, 9/71 units, 5/66 model units):} \texttt{verified-fips-in-rust} (130 inputs hitting \texttt{SHA1.hash}, reaching all 4 original-error units before a content-filter stop at \qty{268}{\second}), \texttt{LeanPi} (3 inputs reaching 1 of 34 faulty units, \texttt{Templates.arguments}, via \texttt{Templates.expand}), \texttt{go-mcts} (4 inputs hitting \texttt{Go.key}, 1/1 unit), and \texttt{tensor-sieve} (5 inputs hitting 3 of 5 faulty units).
  \item \textbf{Unjudged answer differences outside the 71 faulty units (34 candidates across 9 models):} \texttt{leanin} (1, on \texttt{Pool.take}), \texttt{csc2421-\allowbreak individual-\allowbreak project} (2), \texttt{queen-domination} (3), \texttt{right-byte} (8, where the C driver returned all zeros on every input), \texttt{deepseek-harness-proof} (4), \texttt{FN} (6), \texttt{lean\_milhouse} (3), \texttt{lean4-partax} (5, on parser functions outside the 17 recorded units after a retry succeeded), and \texttt{fiduflow} (2). None of the 34 touches the 61 missed faulty model units (plain-random and original-only runs on \diffo{}'s harnesses likewise surfaced 9 and 6 unjudged differences outside the 71 faulty units).
  \item \textbf{Harness or one-sided refusal artifacts (11 candidates across 4 models):} \texttt{vdsi} (1, snapshot fixture pointed to a directory), \texttt{logic-lineages-papers} (6, Python recursion limit and input checks), \texttt{Grid-Forest} (2, original's own fingerprint and cross-section checks), and \texttt{dart-lean} (2, printing a Lean proposition beside dataset text).
  \item \textbf{Provider content-filter refusals (3 models, 0 candidates):} \texttt{writ}, \texttt{zcash-\allowbreak sighash-\allowbreak lean}, and \texttt{evidence-\allowbreak audit} were refused twice before emitting a script. None of the three contains counted errors.
\end{itemize}

\end{document}